\pdftrailerid{}
\PassOptionsToPackage{unicode}{hyperref}
\PassOptionsToPackage{hyphens}{url}
\documentclass[
  11pt,
]{article}
\usepackage{xcolor}
\usepackage[margin=0.9in]{geometry}
\usepackage{amsmath,amssymb}
\usepackage{iftex}
\ifPDFTeX
  \usepackage[T1]{fontenc}
  \usepackage[utf8]{inputenc}
  \usepackage{textcomp}
\else
  \usepackage{unicode-math}
  \defaultfontfeatures{Scale=MatchLowercase}
  \defaultfontfeatures[\rmfamily]{Ligatures=TeX,Scale=1}
\fi
\usepackage{lmodern}
\ifPDFTeX\else
\fi
\IfFileExists{upquote.sty}{\usepackage{upquote}}{}
\IfFileExists{microtype.sty}{  \usepackage[]{microtype}
  \UseMicrotypeSet[protrusion]{basicmath}
}{}
\makeatletter
\@ifundefined{KOMAClassName}{  \IfFileExists{parskip.sty}{    \usepackage{parskip}
  }{    \setlength{\parindent}{0pt}
    \setlength{\parskip}{6pt plus 2pt minus 1pt}}
}{  \KOMAoptions{parskip=half}}
\makeatother
\usepackage{longtable,booktabs,array}
\usepackage{caption}
\usepackage{calc}
\usepackage{etoolbox}
\makeatletter
\patchcmd\longtable{\par}{\if@noskipsec\mbox{}\fi\par}{}{}
\makeatother
\IfFileExists{footnotehyper.sty}{\usepackage{footnotehyper}}{\usepackage{footnote}}
\makesavenoteenv{longtable}
\usepackage{graphicx}
\makeatletter
\newsavebox\pandoc@box
\newcommand*\pandocbounded[1]{  \sbox\pandoc@box{#1}  \Gscale@div\@tempa{\textheight}{\dimexpr\ht\pandoc@box+\dp\pandoc@box\relax}  \Gscale@div\@tempb{\linewidth}{\wd\pandoc@box}  \ifdim\@tempb\p@<\@tempa\p@\let\@tempa\@tempb\fi  \ifdim\@tempa\p@<\p@\scalebox{\@tempa}{\usebox\pandoc@box}  \else\usebox{\pandoc@box}  \fi}
\def\fps@figure{htbp}
\makeatother
\usepackage{booktabs}
\usepackage{caption}
\AtBeginDocument{}
\usepackage{bookmark}
\IfFileExists{xurl.sty}{\usepackage{xurl}}{}
\makeatletter
\@ifundefined{xmpquote}{}{}
\makeatother
\hypersetup{
  pdftitle={Three-body corrections to the contact-force viscosity of Brownian spheres with weak hydrodynamic interactions},
  pdfauthor={Zijian Liu, Julian Olszewski, Jie Xu},
  hidelinks,
  pdfcreator={LaTeX}}

\title{Three-body corrections to the contact-force viscosity of Brownian
spheres with weak hydrodynamic interactions}
\author{Zijian Liu \and Julian Olszewski \and Jie Xu\(^{*}\)}
\date{}

\begin{document}
\maketitle

\vspace{-2.4em}
\begin{center}\small
Department of Mechanical and Industrial Engineering, University of Illinois Chicago,\\
842 West Taylor Street, MC 251, Chicago, IL 60607, USA\\[3pt]
Zijian Liu and Julian Olszewski contributed equally to this work.\\
$^{*}$Corresponding author: Jie Xu, \href{mailto:jiexu@uic.edu}{jiexu@uic.edu}\\[3pt]
ORCID: Zijian Liu \href{https://orcid.org/0009-0000-6014-1268}{0009-0000-6014-1268}, Julian Olszewski \href{https://orcid.org/0009-0006-2346-8097}{0009-0006-2346-8097},\\
Jie Xu \href{https://orcid.org/0000-0001-5765-7431}{0000-0001-5765-7431}\\[3pt]
Running head: Three-body contact viscosity with weak hydrodynamic interactions
\end{center}

\section{Abstract}\label{abstract}

In a dilute suspension of Brownian hard spheres, particle contacts
contribute to the low-shear viscosity at second and third order in the
volume fraction. Without hydrodynamic interactions, the three
contributions obtained by superposing pair responses cancel exactly at
third order. The three-body coefficient then comes entirely from the
correction that restores the no-flux condition at contact. We ask how
weak hydrodynamic interactions change this balance and whether the pair
response predicts the change in the three-body coefficient. We expand
both coefficients in the ratio of the hydrodynamic radius to the
excluded-volume radius and normalize each by its value without
hydrodynamic interactions. We calculate the superposition contribution
analytically and the energy of the correction variationally.
Superposition now gives a positive linear term. Hydrodynamic
interactions also weaken the flux that drives the correction, and the
resulting loss of energy offsets about two fifths of that term. The
linear and quadratic coefficients are 0.463 and 0.0875 for three
spheres, compared with 0.500 and 0.277 for a pair. We evaluate residual
bounds in floating-point arithmetic. Their interpretation as bounds on
the viscosity requires a finite-energy correction and vanishing boundary
terms at large separation. At a radius ratio of 0.2 the two quadratic
expansions differ by 1.4\%, even though superposition accounts for only
one sixth of the three-body result at this order. Including our estimate
of the cubic terms reverses the ordering of the two truncated expansions
at this radius ratio.

\noindent\small \textbf{Keywords.} colloidal suspensions; diffusive
flux; pair superposition; suspension rheology; variational bounds

\normalsize

\section{1. Introduction}\label{introduction}

The low-shear viscosity of a Brownian suspension includes a contribution
from the forces between its particles. Flow distorts the particle
distribution, Brownian motion restores it, and the distorted
distribution transmits a net stress through particle contacts. In a
dilute suspension of hard spheres the leading contribution is of second
order in the volume fraction and is determined by isolated pairs
{[}1{]}, {[}2{]}, {[}3{]}, {[}4{]}. At third order, the stress depends
on how a third sphere changes the probability that the other two meet at
a given orientation.

For particles kept apart by surface charge or a grafted layer, the
two-radius model lets us vary the strength of the hydrodynamic
interactions {[}5{]}, {[}6{]}, {[}7{]}, {[}8{]}. The hydrodynamic radius
\(a\) sets the drag and the flow generated by each particle, and the
excluded-volume radius \(b\) sets the minimum center separation \(2b\).
The pair contribution is known as a function of \(\xi=a/b\) {[}4{]},
{[}8{]}. To describe higher concentrations, Aslanis and de Graaf {[}8,
Eqs.~(26) and (31){]} multiply this contribution by a
concentration-dependent factor. The linear term in the concentration
expansion of this factor is independent of \(\xi\) in one closure and
first depends on \(\xi\) at order \(\xi^3\) in the other. Both closures
therefore predict that, through second order in \(\xi\), the three-body
coefficient changes in the same proportion as the pair coefficient. We
call this prediction pair scaling.

The limit \(\xi=0\) gives a reason to question pair scaling. For hard
spheres without hydrodynamic interactions, Olszewski et al. {[}9{]}
showed that the three contributions of superposed pair responses to the
third-order contact stress cancel exactly, as found earlier by
Lionberger {[}10, Eqs.~(A.61) and (A.62){]}. The superposed response
solves the bulk diffusion equation but leaves a flux error at each
contact. Under the conditions stated in Ref.~{[}9, Proposition~1{]}, the
energy of the correction that cancels this flux error accounts for the
entire three-body coefficient. The same coefficient enters the first
density correction to the amplitude of the long-time shear-stress tail
{[}11{]}. For long-time self-diffusion in the same system, restoring
zero normal flux at contact lowers the second-order coefficient in
volume fraction relative to the prediction from pair superposition
{[}12{]}.

At small but finite \(\xi\), hydrodynamic interactions reduce the
relative mobility of two spheres along their line of centers. For an
isolated pair, diffusion must balance the normal flux that shear would
produce at contact. With lower mobility, this balance requires a steeper
radial gradient of the pair distribution, and the distortion at contact
grows. For three spheres, the flux error left by superposition is itself
diffusive. The same reduction in mobility therefore tends to weaken the
source of the three-body correction. Pair scaling would require the sum
of the superposition contribution and the correction energy to change by
the same fraction as the pair coefficient.

Wajnryb and Dahler {[}3, Eqs.~(5.31)--(5.33){]} expressed the
contribution with hydrodynamic interactions in terms of the solution of
the three-particle Smoluchowski equation and left that equation
unsolved. Their later evaluation~{[}13{]} reaches second order in
concentration. Calculations of the instantaneous three-sphere viscosity
{[}14{]}, {[}15{]} average over the equilibrium distribution and do not
include its distortion by the flow. For spheres with a screened Coulomb
repulsion, a variational estimate with far-field mobilities {[}16{]}
gave shifts of the third-order coefficient that range from a few percent
to more than its own magnitude, without error bounds. Microstructural
theories of concentrated suspensions close the pair equation with
approximate three-particle distributions {[}17{]}, {[}18{]}, {[}19{]},
{[}20{]}, and a calculated coefficient provides a test of such closures.

Here we expand the three-body contact-force coefficient through second
order in \(\xi\). We calculate the contribution of superposed pair
responses in closed form and bound the correction energy using the
residual of a variational solution. The decrease in correction energy
offsets about two fifths of the positive linear term from superposition.
After normalization by the respective values at \(\xi=0\), both the
linear and the quadratic coefficients are smaller for three spheres than
for a pair. The calculation concerns the contact-force stress at weak
coupling and does not include lubrication or three-body hydrodynamic
stresses.

\section{2. Model and formulation}\label{model-and-formulation}

\subsection{2.1 Two-radius model}\label{two-radius-model}

We consider spheres of hydrodynamic radius \(a\) and excluded-volume
radius \(b>a\) in a Newtonian solvent of viscosity \(\eta_s\) under
simple shear \(\mathbf u^\infty=\dot\gamma y\,\mathbf e_x\)
(Figure~1(a)). The solvent obeys the no-slip condition at radius \(a\)
and flows freely through the region between \(a\) and \(b\). The outer
radius \(b\) represents a steep interparticle repulsion, for example
from surface charge or a grafted polymer layer {[}8{]}.

Length and time units are \(b\) and \(b^2/D_0\), where
\(D_0=k_BT/(6\pi\eta_sa)\) is the isolated-sphere diffusivity. In these
units, the minimum center separation is 2. The Péclet number
\(\mathrm{Pe}=\dot\gamma b^2/D_0\) measures the shear rate. For weak
coupling we expand in \(\xi=a/b\), the reciprocal of \(\Lambda\) in
Ref.~{[}8{]}.

A force on sphere \(j\) moves sphere \(i\) through the solvent. In units
of the isolated-sphere mobility, \[
\mathbf D_{ii}=\mathbf I,\qquad
\mathbf D_{ij}=\frac{3\xi}{4r_{ij}}\left(\mathbf I+\hat{\mathbf r}_{ij}\hat{\mathbf r}_{ij}\right)\equiv\xi\,\mathbf T(\mathbf r_{ij})\quad(i\neq j),\tag{1}
\] where \(\mathbf r_{ij}\) is the vector between the two centers,
\(r_{ij}\) its length and \(\hat{\mathbf r}_{ij}\) its direction. This
Oseen form is the leading term at large separation. The finite size of
the spheres corrects it at order \(\xi^3\) {[}21{]}, {[}22{]}. Two
further effects also begin at this order: neighboring spheres disturb
the imposed flow through their stresslets, and contact forces induce
stresslets that add to the stress. Hydrodynamic reflections change the
self-mobility at order \(\xi^4\). Equation~(1) therefore suffices
through second order in \(\xi\), as we test for pairs in Sec.~3.

This theoretical study involved no human or animal subjects and required
no ethics approval.

\subsection{2.2 Contact-force viscosity}\label{contact-force-viscosity}

The stress from contact forces is proportional to the shear anisotropy
of the pair distribution function \(g\) at contact. In the Oseen model
its contribution to the low-shear viscosity through relative order
\(\xi^2\) is \[
\frac{\eta_{\rm contact}}{\eta_s}=-\frac{27\,\xi\phi_b^2}{2\pi\,\mathrm{Pe}}\oint n_xn_y\,g(2\mathbf n)\,d\Omega=\xi\left[c_2(\xi)\phi_b^2+c_3(\xi)\phi_b^3+\cdots\right],\tag{2}
\] where \(\mathbf n\) is the unit contact normal and \(\phi_b\) the
volume fraction based on \(b\). In terms of \(\phi_a=\xi^3\phi_b\), the
two prefactors are \((b/a)^5\) and \((b/a)^8\) {[}9, Eq.~(28){]}. We
take the zero-shear limit first, so the argument of \(c_3\) is \(\xi\).
In Ref.~{[}9{]} it was \(\mathrm{Pe}\). After factoring out \(\xi\) in
Eq.~(2), we recover \(c_2(0)=12/5\) and the zero-shear value \(c_3(0)\)
of Ref.~{[}9, Eq.~(4){]}. We seek the coefficients in \[
\frac{c_3(\xi)}{c_3(0)}=1+k_1\xi+k_2\xi^2+O(\xi^3).\tag{3}
\] If the third-order term followed the pair term, they would be
\(k_1=1/2\) and \(k_2=31/112\simeq0.277\) (Sec.~3).

\subsection{2.3 Superposition value and correction
energy}\label{superposition-value-and-correction-energy}

At low shear rate the distribution function of three particles is
\(g_3=1+\mathrm{Pe}\,\Psi+O(\mathrm{Pe}^2)\). The response \(\Psi\)
obeys the diffusion equation \[
\sum_{i,j}\nabla_i\cdot(\mathbf D_{ij}\cdot\nabla_j\Psi)=0,\tag{4}
\] and the relative flux normal to each contact vanishes. With
\(\mathbf n\) pointing from sphere \(i\) to sphere \(j\) at contact,
this condition reads \[
\mathbf n\cdot\sum_k(\mathbf D_{jk}-\mathbf D_{ik})\cdot\nabla_k\Psi=2n_xn_y.\tag{5}
\] For a pair, \(\psi_\xi(\mathbf r)=F_\xi(r)\,\hat r_x\hat r_y\)
(Supplementary Material, Eq.~(S4)). The sum \(\Psi_{\rm sup}\) of the
three pair responses satisfies Eq.~(4) but not Eq.~(5). With spheres 1
and 2 in contact, let \(\mathbf s\) and \(\mathbf t\) point from their
centers to sphere 3 (Figure~1(b)). Superposition leaves the flux error
\[
e_\xi=\left(1-\frac{3\xi}{4}\right)\mathbf n\cdot\left[\nabla\psi_\xi(\mathbf s)-\nabla\psi_\xi(\mathbf t)\right]+\xi\,\mathbf m\cdot\left[\nabla\psi_\xi(\mathbf s)+\nabla\psi_\xi(\mathbf t)\right],\qquad \mathbf m=[\mathbf T(\mathbf t)-\mathbf T(\mathbf s)]\cdot\mathbf n.\tag{6}
\] The first term weights the flux difference due to sphere 3 by the
relative mobility at contact. The second comes from the flow driven by
the Brownian force on sphere 3.

\begin{figure}
\centering
\includegraphics[width=0.92\linewidth,height=\textheight,keepaspectratio,alt={Two-radius model. (a) Two spheres in simple shear. At contact the dashed exclusion boundaries of radius b touch. A solvent gap of width 2(b-a) separates the no-slip surfaces of radius a. (b) Third sphere near a pair in contact. The correction \textbackslash chi cancels the flux error e\_\textbackslash xi that superposed pair responses leave at the contact.}]{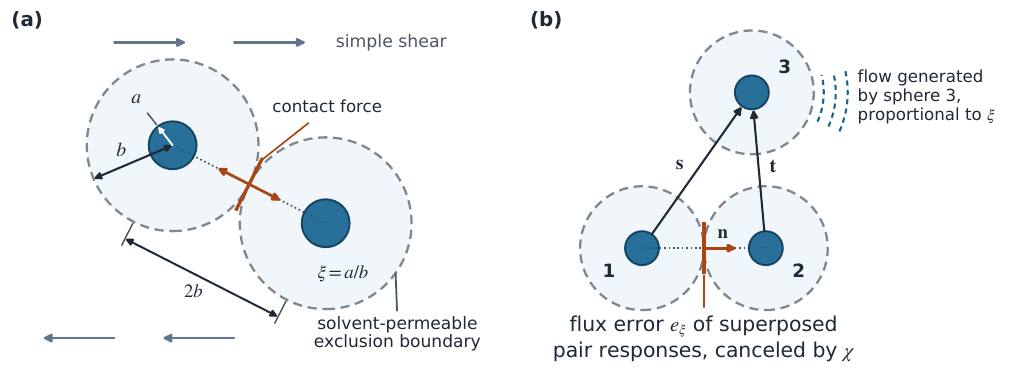}
\caption{Two-radius model. (a) Two spheres in simple shear. At contact
the dashed exclusion boundaries of radius \(b\) touch. A solvent gap of
width \(2(b-a)\) separates the no-slip surfaces of radius \(a\). (b)
Third sphere near a pair in contact. The correction \(\chi\) cancels the
flux error \(e_\xi\) that superposed pair responses leave at the
contact.}
\end{figure}

The physical correction \(\chi=\Psi-\Psi_{\rm sup}\) cancels this error.
For two fields \(f\) and \(v\) of the three positions we define \[
\mathcal D_\xi[f,v]=\int\sum_{i,j}\nabla_if\cdot\mathbf D_{ij}\cdot\nabla_jv\,dX=\mathcal D_0[f,v]+\xi\,\mathcal D_1[f,v],\tag{7}
\] which gives the diffusive dissipation for \(v=f\). We write
\(\langle f,v\rangle\) for the integral of \(fv\) over configurations
with spheres 1 and 2 in contact. The finite-energy weak solution
\(\chi_w\) (Supplementary Material, Sec.~S1.3) has normalized energy \[
\Theta(\xi)=K\max_f\left\{\langle f,e_\xi\rangle-\frac16\mathcal D_\xi[f,f]\right\}=\frac K6\mathcal D_\xi[\chi_w,\chi_w],\qquad K=\frac{81}{32\pi^2},\tag{8}
\] where the maximum is taken over fields of finite energy that are
symmetric under exchange of the particles. Under the conditions below,
Eq.~(2) gives \[
c_3(\xi)=c_3^{\rm sup}(\xi)+\Theta(\xi),\tag{9}
\] as derived in Supplementary Material, Sec.~S1. Here \(c_3^{\rm sup}\)
is the value obtained when the three-particle distribution in the pair
equation is approximated by the product of pair distributions. The
coefficients of its expansion are exact: \[
\begin{aligned}
c_3^{\rm sup}(\xi)&=s_1\xi+s_2\xi^2+O(\xi^3),\\
s_1&=\frac{9777}{700}-18\ln2\simeq1.4905,\qquad
s_2=\frac{72}{5}\ln2-\frac{165093}{17920}\simeq0.7685.
\end{aligned}\tag{10}
\] At \(\xi=0\), superposition contributes nothing, so Eq.~(9) gives
\(c_3(0)=\Theta(0)\) under the conditions of Ref.~{[}9,
Proposition~1{]}.

For \(\xi<2/3\) the dissipation in Eq.~(7) is positive, so Eq.~(8)
defines \(\Theta\). For Eq.~(9) to hold in the Oseen model, \(\chi\)
must equal the maximizer \(\chi_w\), and boundary terms at large
separation must vanish (Supplementary Material, Sec.~S1.7). Wajnryb and
Dahler {[}3, p.~254{]} likewise assume convergence of their three-body
Brownian integral. The coefficients of \(\Theta\) and their bounds
require neither assumption.

\section{3. Pair coefficient and range of the
expansion}\label{pair-coefficient-and-range-of-the-expansion}

For pairs, Eq.~(2) gives \(c_2(\xi)=-\frac{18}{5}F_\xi(2)\) through
second order. The full response \(F_\xi^{\rm full}\) includes the
complete mobilities and the disturbed flow. Stresslets induced by
contact forces multiply the stress by \(1-A_c\), where
\(A_c=\frac58\xi^3+O(\xi^5)\) is the relative reduction in approach
velocity at contact {[}8, Eqs.~(19), (22) and (23){]}. Thus \[
\frac{c_2(\xi)}{c_2(0)}=1+\frac12\xi+\frac{31}{112}\xi^2-\frac{4003}{3584}\xi^3+O(\xi^4),\tag{11}
\] in agreement with the series of Ref.~{[}8, Eq.~(37){]}. The cubic
coefficient shows the size of the effects that Eq.~(1) omits. The Oseen
mobility contributes \(589/3584\), the finite size of the spheres
\(-1/32\), and the two stresslet effects \(-5/8\) each. Stresslets
therefore dominate the first omitted order.

We compared Eq.~(11) with a calculation that uses complete two-sphere
mobility functions {[}23{]} (Supplementary Material, Sec.~S2). The
quadratic expansion is 0.88\% too high at \(\xi=0.2\) and 2.9\% too high
at \(\xi=0.3\). At stronger coupling the pair factor \(c_2(\xi)/c_2(0)\)
passes through a maximum near \(\xi=0.4\) and falls below 1 near
\(\xi=0.71\), which the expansion does not describe (Figure~2(a)). As a
test of the two-sphere functions, we also calculated the coefficients of
\(\phi_a^2\) near the hard-sphere limit, at \(b/a=1.00001\). They are
5.0023 for the hydrodynamic stress and 0.9129 for the Brownian and
interparticle stresses, compared with the published values 5.0023
{[}15{]} and 0.9125 {[}3{]}.

\begin{figure}
\centering
\includegraphics[width=0.98\linewidth,height=\textheight,keepaspectratio,alt={Pair and three-body coefficients relative to their values without coupling. (a) Pair coefficient from complete two-sphere functions (circles) and quadratic expansion (line). Shading spans the shell ratios 1.03\textbackslash le b/a\textbackslash le1.30 considered in Ref.~{[}8, Figures~9 and 10{]}, including the reinterpretation of the volume fractions of poly(methyl methacrylate) spheres. (b) Quadratic expansions for the pair (solid) and for three bodies (dashed), and values at finite \textbackslash xi for the pair (diamonds) and for three bodies (squares). Both sets of symbols use the Oseen mobility and omit stresslets.}]{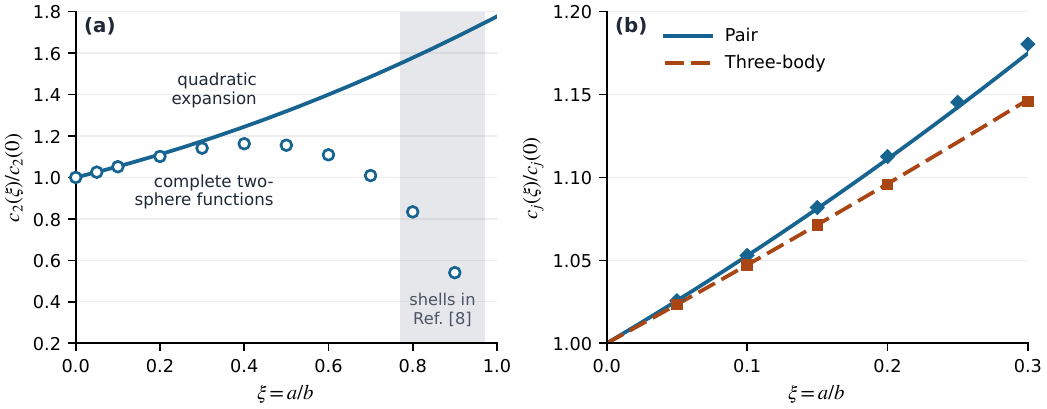}
\caption{Pair and three-body coefficients relative to their values
without coupling. (a) Pair coefficient from complete two-sphere
functions (circles) and quadratic expansion (line). Shading spans the
shell ratios \(1.03\le b/a\le1.30\) considered in Ref.~{[}8, Figures~9
and 10{]}, including the reinterpretation of the volume fractions of
poly(methyl methacrylate) spheres. (b) Quadratic expansions for the pair
(solid) and for three bodies (dashed), and values at finite \(\xi\) for
the pair (diamonds) and for three bodies (squares). Both sets of symbols
use the Oseen mobility and omit stresslets.}
\end{figure}

\section{4. Three-body coefficient}\label{three-body-coefficient}

\subsection{4.1 Variational estimates}\label{variational-estimates}

We expand the trial field in Eq.~(8) in functions of the three
separations that carry the angular dependence of simple shear. The
functions decay exponentially with separation over a length \(\ell\).
Their polynomial degree \(P\) sets their number, which is 492 at
\(P=16\). Table~1 gives the results for two values of \(\ell\). At
\(\ell=2.0\), \(c_3(0)\) lies \(2.7\times10^{-5}\) below the lower
endpoint of the interval reported in Ref.~{[}9{]}. This agreement is a
consistency check, since we chose the integration box and quadrature to
keep \(c_3(0)\) below the upper endpoint. The slope \(k_1\) is the ratio
of two estimates and decreases as the trial space grows. At \(\ell=1.3\)
it is 0.4830 for \(P=6\), 0.4661 for \(P=8\) and 0.4635 for \(P=16\).
Trial functions with algebraic decay give 0.4633, and so does a
separately written program (Supplementary Material, Sec.~S3).

\begin{table}[!htbp]
\centering
\caption{Variational estimates at degree \(P=16\).}
\begin{tabular}{@{}lcc@{}}
\toprule\noalign{}
Quantity & \(\ell=1.3\) & \(\ell=2.0\) \\
\midrule\noalign{}
\(c_3(0)\) & 1.826481 & 1.826667 \\
\(c_3'(0)\) & 0.84654 & 0.84630 \\
\(k_1\) & 0.46348 & 0.46330 \\
\(k_2\) & 0.08745 & 0.08746 \\
\bottomrule
\end{tabular}
\end{table}

\subsection{4.2 Origin of the smaller
slope}\label{origin-of-the-smaller-slope}

The slope of the three-body coefficient is the sum of two parts with
opposite signs, \(c_3'(0)=s_1+\Theta'(0)=1.490-0.644=0.846\).
Superposition alone would raise the coefficient by \(1.490\xi\). The
energy of the correction decreases with coupling and offsets 43\% of
this increase. The resulting slope is smaller than \(c_3(0)/2=0.913\),
the value for which the three-body coefficient would follow the pair.

The largest contribution to the decrease comes from the factor
\(1-3\xi/4\) in Eq.~(6), which is the relative mobility of two spheres
in contact. A lower mobility acts on the pair response and on the
correction in opposite ways. The pair response is driven by the imposed
flow and opposed by diffusion, so it grows when the mobility decreases.
The correction is driven by a flux error that is itself diffusive, so
its source weakens when the mobility decreases. This effect changes the
energy at the rate \(-\frac32\Theta(0)=-2.740\). The other contributions
to \(\Theta'(0)\) are \(+1.632\) from the stronger pair response,
\(-0.520\) from the flow generated by sphere 3 and \(+0.984\) from the
lower dissipation of the correction.

\subsection{4.3 Error bounds}\label{error-bounds}

The slope depends on \(\chi_0=\chi_w(0)\), which is known only
approximately. We control the error with a residual identity for
variational problems {[}24{]}. Let \(f\) be a trial field with error
\(\delta=\chi_0-f\), and let \(e_0\) and \(e_1\) be the first two
coefficients in the expansion of \(e_\xi\). Let the field \(p\)
approximate the solution \(p^*\) of the linear problem
\(\mathcal D_0[p^*,v]=3\langle v,e_1\rangle-\mathcal D_1[f,v]\), which
holds for all fields \(v\). Then \[
\frac{\Theta'(0)}{K}=\langle f,e_1\rangle-\frac{\mathcal D_1[f,f]}{6}+\frac{\mathcal R_f(p)}{3}+\frac{\mathcal D_0[p^*-p,\delta]}{3}-\frac{\mathcal D_1[\delta,\delta]}{6},\tag{12}
\] where \(\mathcal R_f(p)=3\langle p,e_0\rangle-\mathcal D_0[f,p]\) is
the residual of \(f\). The first three terms are computed. The last two
are of second order in the errors, and we bound them through the energy
norms of \(p^*-p\) and \(\delta\). The norms are bounded through the
residuals by one of two inequalities of Ref.~{[}9{]}: a Hardy and trace
inequality, or a sharper inequality along rays of fixed triangle shape.
Two more auxiliary fields give bounds on \(k_2\) (Supplementary
Material, Sec.~S4).

We carried out two evaluations with different inputs (Table~2).
Evaluation~A takes \(\Theta(0)\) from the published interval of
Ref.~{[}9{]}. Evaluation~B uses the formulation and the trial functions
of Ref.~{[}9{]} and computes all numerical inputs itself. Every interval
lies below the pair value. In the least accurate case, all residual
norms would have to be more than four times larger before the interval
for \(k_1\) reached \(1/2\). The variational estimates at \(\ell=2.0\)
lie inside all intervals. The estimate \(k_1=0.46348\) at \(\ell=1.3\)
lies just above the upper end for evaluation~A, as expected for a
sequence that decreases toward its limit. These bounds are numerical:
the inequalities are analytical, but the integrals are evaluated in
floating-point arithmetic without interval arithmetic (Supplementary
Material, Sec.~S7).

\begin{table}[!htbp]
\centering
\caption{Numerical bounds on the coefficients in Eq.~(3), rounded
outward.}
\begin{tabular}{@{}
  >{\raggedright\arraybackslash}p{(\linewidth - 6\tabcolsep) * \real{0.3412}}
  >{\raggedright\arraybackslash}p{(\linewidth - 6\tabcolsep) * \real{0.2118}}
  >{\centering\arraybackslash}p{(\linewidth - 6\tabcolsep) * \real{0.2235}}
  >{\centering\arraybackslash}p{(\linewidth - 6\tabcolsep) * \real{0.2235}}@{}}
\toprule\noalign{}
\begin{minipage}[b]{\linewidth}\raggedright
Evaluation and source of \(c_3(0)\)
\end{minipage} & \begin{minipage}[b]{\linewidth}\raggedright
Inequality
\end{minipage} & \begin{minipage}[b]{\linewidth}\centering
\(k_1\)
\end{minipage} & \begin{minipage}[b]{\linewidth}\centering
\(k_2\)
\end{minipage} \\
\midrule\noalign{}
A, interval of Ref.~{[}9{]} & ray & \([0.46317, 0.46337]\) &
\([0.0872, 0.0878]\) \\
B, this work & ray & \([0.46266, 0.46382]\) & \([0.0868, 0.0886]\) \\
B, this work & Hardy and trace & \([0.46118, 0.46514]\) &
\([0.0782, 0.0986]\) \\
Pair coefficient & & \(1/2=0.5000\) & \(31/112=0.2768\) \\
\bottomrule
\end{tabular}
\end{table}

\subsection{4.4 Soft repulsion}\label{soft-repulsion}

We repeated the calculation for spheres with the inverse-power repulsion
\(U/k_BT=(2/r)^n\) at \(n=96\), using the Rotne--Prager--Yamakawa
mobility {[}21{]}, {[}22{]} and separate trial functions and quadrature.
For three trial spaces of increasing size, \(k_1\) is 0.478, 0.469 and
0.466. All are below the pair slope of 0.496 for the same potential, and
the loss of correction energy again offsets about 43\% of the
superposition slope. The calculation supports the sign and the origin of
the difference between pair and three-body slopes. It does not determine
the limit of hard contact: at \(n=192\) and 384 the contact layer was
not resolved, and quantitative comparisons with limits set in advance
were inconclusive (Supplementary Material, Sec.~S8).

\section{5. Comparison with pair scaling and
closures}\label{comparison-with-pair-scaling-and-closures}

Pair scaling assumes that \(c_3(\xi)/c_3(0)\) equals the pair factor.
The comparison concerns only this relative dependence and uses our value
of \(c_3(0)\), which differs from the values that the closures of
Ref.~{[}8{]} imply. The normalized slope \(k_1\) is 7\% smaller than the
pair value, and the quadratic coefficient is smaller by a factor of
three (Figure~2(b)). At sufficiently small \(\xi\) the three-body factor
therefore lies below the pair factor. At \(\xi=0.2\) the quadratic
expansion for the pair is 1.4\% above that for three bodies. At
\(\phi_b=0.2\) this difference changes the sum of the two terms in
Eq.~(2) by 0.2\%. Including the cubic terms reverses the ordering of the
two approximations (Sec.~6).

Superposition of pair responses is a much poorer approximation. At
\(\xi=0.2\) it gives \(c_3^{\rm sup}=0.33\), whereas the quadratic
estimate that includes the correction energy is 2.00. Without coupling
it gives zero for two reasons. The contribution of the contacting pair,
\(39/40\), cancels that of the other two pairs. A separate term, which
describes third spheres in equilibrium with the pair, vanishes since the
pair response decays exactly as \(r^{-3}\). Coupling removes both
cancellations. To first order, the two parts become \(0.426\xi\) and
\(1.064\xi\).

Closures that replace \(\Psi\) by a weighted sum of pair responses can
be evaluated with the same integrals. We applied the five sets of
weights in Ref.~{[}9, Table~3{]} through second order in \(\xi\), with
the contact stress of Eq.~(2) (Supplementary Material, Sec.~S5). None of
them reproduces both the value and the slope of \(c_3\). Our extension
of the closure with the weights of Russel and Gast {[}17{]} comes
closest at \(\xi=0\), where the result is 11\% too high. The slope is
1.79 instead of 0.846, and at \(\xi=0.2\) the result is 22\% above our
quadratic estimate. Superposition, to which the hypernetted-chain
closure reduces at this order in concentration {[}10{]}, {[}19{]}, and a
closure that keeps third spheres in equilibrium give zero at \(\xi=0\).
The two sets of weights of Percus--Yevick type {[}18{]}, {[}19{]} give
negative values there.

\section{6. Discussion and
conclusions}\label{discussion-and-conclusions}

The expansion shows how the three-body contact-force viscosity responds
to hydrodynamic coupling. Coupling strengthens the response of each pair
to the flow, but it weakens the correction that three particles require
beyond these responses. At small \(\xi\) the three-body coefficient
therefore increases with coupling less than the pair coefficient,
relative to their values without coupling. The dependence on \(\xi\)
that follows from the closures of Ref.~{[}8{]} is thus not exact at
third order in concentration, and the difference begins at first order
in \(\xi\).

In the Oseen model, Eq.~(9) rests on the two unproved assumptions of
Sec.~2.3. Its application through second order also requires the
mobility expansion of Sec.~2.1. The exact coefficients \(s_1\) and
\(s_2\), the energy \(\Theta\) and its bounds are independent of these
assumptions.

The first omitted terms have opposite signs. The cubic coefficient is
\(-1.12\) for the pair. For three bodies we estimate \(+2.24\)
(Supplementary Material, Sec.~S6). This estimate requires the conditions
of Sec.~2.3 at third order and has no error bound. At \(\xi=0.2\), the
expansions through third order give 1.102 for the pair and 1.114 for
three bodies. The reversal between the quadratic and cubic
approximations shows how sensitive the comparison is to the order of
truncation. The ratio \(b/a=5\) illustrates weak coupling and sets no
limit of validity. The shells that Ref.~{[}8{]} considers for data on
charged and sterically stabilized spheres have \(b/a\) between 1.03 and
1.30. There the quadratic pair expansion errs by more than 70\%, and the
present results do not apply. The largest contribution to the three-body
cubic coefficient comes from the conversion to mean strain. It enters
twice, through the flow that drives the pair response and through the
stresslets induced by the contact forces (Supplementary Material,
Sec.~S6).

The calculation covers the contact-force stress only. For pairs at
\(\xi=0.3\), the Brownian and hydrodynamic stresses together amount to
about 0.24\% of the contact-force stress. Their three-body parts are not
included. Lubrication, which controls the relative motion near \(b=a\),
is not included either.

The expansion separates two approximations. Pair scaling needs the
three-body coefficient without coupling as input, and its linear
coefficient is then 8\% too large. Superposition needs no three-body
input but misses most of the coefficient. At \(b/a=5\), pair scaling
overestimates the three-body factor by 1.4\% in the quadratic expansions
and underestimates it by about 1.1\% in the estimated cubic expansions.
Superposition accounts for only one sixth of the quadratic approximation
to the three-body coefficient.

\noindent\textbf{Supplementary material.} The supplement gives the derivation
(S1), pair and variational calculations (S2, S3), error bounds (S4),
closures (S5), cubic terms and range of the expansion (S6), numerical
checks (S7) and results for soft repulsion (S8).

\noindent\textbf{Acknowledgments.} Claude Code and Codex assisted with the
numerical programs and the comparison of independent calculations. Codex
also assisted with a symbolic derivation and an independent quadrature
to check the signs and normalization in Table~S1. Deterministic solvers
evaluated the variational functionals.

\noindent\textbf{Research ethics.} Not applicable.

\noindent\textbf{Informed consent.} Not applicable.

\noindent\textbf{Author contributions.} All authors have accepted responsibility
for the entire content of this manuscript and approved its submission.
Zijian Liu contributed to conceptualization, formal analysis,
investigation, writing the original draft, and review and editing.
Julian Olszewski contributed to conceptualization, formal analysis,
investigation, funding acquisition, writing the original draft, and
review and editing. Jie Xu contributed to conceptualization,
methodology, software, supervision, and review and editing.

{\interlinepenalty=10000 \noindent\textbf{Use of Large Language Models, AI and Machine Learning Tools.}
The authors used Claude Opus 5.5--5.6 and Fable 5.2 (Anthropic, through
Claude Code) and GPT-6.1--6.3 (OpenAI, through Codex) for the
computational work described in the acknowledgments. Claude Code and
Codex also assisted with reference checks and manuscript editing. Gemini
4 Neon (Google, through Antigravity) assisted with critical review and
reference checks. The authors are responsible for the accuracy,
originality and final content of this work.\par}

\noindent\textbf{Conflict of interest.} The authors state no conflict of
interest.

\noindent\textbf{Research funding.} Julian Olszewski received a Chancellor's
Undergraduate Research Award (CURA) from the University of Illinois
Chicago.

\noindent\textbf{Data availability.} The authors will make the final version of
the data and code publicly available through INDIGO after peer review
(\url{https://doi.org/10.25417/uic.35468920}).

\section{References}\label{references}

\raggedright

{[}1{]} G. K. Batchelor, ``The effect of Brownian motion on the bulk
stress in a suspension of spherical particles,'' \emph{J. Fluid Mech.},
vol. 83, no. 1, pp.~97--117, 1977,
\url{https://doi.org/10.1017/S0022112077001062}.

{[}2{]} B. Cichocki and B. U. Felderhof, ``Long-time self-diffusion
coefficient and zero-frequency viscosity of dilute suspensions of
spherical Brownian particles,'' \emph{J. Chem. Phys.}, vol. 89, no. 6,
pp.~3705--3709, 1988, \url{https://doi.org/10.1063/1.454891}.

{[}3{]} E. Wajnryb and J. S. Dahler, ``The Newtonian viscosity of a
moderately dense suspension,'' in \emph{Advances in Chemical Physics},
vol. 102, I. Prigogine and S. A. Rice, Eds., John Wiley \& Sons, 1997,
pp.~193--313, \url{https://doi.org/10.1002/9780470141618.ch4}.

{[}4{]} J. Bergenholtz, J. F. Brady, and M. Vicic, ``The non-Newtonian
rheology of dilute colloidal suspensions,'' \emph{J. Fluid Mech.}, vol.
456, pp.~239--275, 2002,
\url{https://doi.org/10.1017/S0022112001007583}.

{[}5{]} B. Cichocki and B. U. Felderhof, ``Linear viscoelasticity of
semidilute hard-sphere suspensions,'' \emph{Phys. Rev. A}, vol. 43, no.
10, pp.~5405--5411, 1991,
\url{https://doi.org/10.1103/PhysRevA.43.5405}.

{[}6{]} J. F. Brady, ``The rheological behavior of concentrated
colloidal dispersions,'' \emph{J. Chem. Phys.}, vol. 99, no. 1,
pp.~567--581, 1993, \url{https://doi.org/10.1063/1.465782}.

{[}7{]} J. Riest, T. Eckert, W. Richtering, and G. Nägele, ``Dynamics of
suspensions of hydrodynamically structured particles: analytic theory
and applications to experiments,'' \emph{Soft Matter}, vol. 11, no. 14,
pp.~2821--2843, 2015, \url{https://doi.org/10.1039/C4SM02816C}.

{[}8{]} D. Aslanis and J. de Graaf, ``Analytic two-radius model for the
zero-shear and high-frequency viscosity of colloidal suspensions,''
arXiv:2611.13982, 2026, \url{https://arxiv.org/abs/2611.13982}.

{[}9{]} J. Olszewski, Z. Liu, and J. Xu, ``Three-body corrections to the
Brownian viscosity of hard spheres without hydrodynamic interactions,''
\emph{Transport Phenomena}, vol. 1, no. 4, 2026, Art. no. 20260139,
\url{https://doi.org/10.1515/tp-2026-0139}.

{[}10{]} R. A. Lionberger, \emph{Rheology, Structure, and Diffusion in
Concentrated Colloidal Dispersions}, Ph.D. dissertation, Princeton, NJ,
USA, Dept. Chem. Eng., Princeton Univ., 1996.

{[}11{]} Z. Liu, J. Olszewski, and J. Xu, ``Long-time shear stress and
density fluctuations in free-draining Brownian hard spheres,''
arXiv:\mbox{\hspace{5.6em}}, 2026.

{[}12{]} Z. Liu, J. Olszewski, and J. Xu, ``Long-time self-diffusion in
free-draining Brownian hard spheres to second order in volume
fraction,'' arXiv:\mbox{\hspace{5.6em}}, 2026.

{[}13{]} E. Wajnryb and J. S. Dahler, ``The viscosity of a moderately
dense, polydisperse suspension of spherical particles,'' \emph{Physica
A}, vol. 253, nos. 1--4, pp.~77--104, 1998,
\url{https://doi.org/10.1016/S0378-4371(97)00682-1}.

{[}14{]} C. U. Thomas and M. Muthukumar, ``Three-body hydrodynamic
effects on viscosity of suspensions of spheres,'' \emph{J. Chem. Phys.},
vol. 94, no. 7, pp.~5180--5189, 1991,
\url{https://doi.org/10.1063/1.460555}.

{[}15{]} B. Cichocki, M. L. Ekiel-Jeżewska, and E. Wajnryb,
``Three-particle contribution to effective viscosity of hard-sphere
suspensions,'' \emph{J. Chem. Phys.}, vol. 119, no. 1, pp.~606--619,
2003, \url{https://doi.org/10.1063/1.1576378}.

{[}16{]} J. Olszewski, Z. Liu, and J. Xu, ``Three-body electroviscosity
of screened-repulsive spheres: Sign reversal beyond effective
hard-sphere mapping,'' arXiv:2612.20177, 2026,
\url{https://arxiv.org/abs/2612.20177}.

{[}17{]} W. B. Russel and A. P. Gast, ``Nonequilibrium statistical
mechanics of concentrated colloidal dispersions: Hard spheres in weak
flows,'' \emph{J. Chem. Phys.}, vol. 84, no. 3, pp.~1815--1826, 1986,
\url{https://doi.org/10.1063/1.450428}.

{[}18{]} N. J. Wagner and W. B. Russel, ``Nonequilibrium statistical
mechanics of concentrated colloidal dispersions: Hard spheres in weak
flows with many-body thermodynamic interactions,'' \emph{Physica A},
vol. 155, no. 3, pp.~475--518, 1989,
\url{https://doi.org/10.1016/0378-4371(89)90003-4}.

{[}19{]} R. A. Lionberger and W. B. Russel, ``Effectiveness of
nonequilibrium closures for the many body forces in concentrated
colloidal dispersions,'' \emph{J. Chem. Phys.}, vol. 106, no. 1,
pp.~402--416, 1997, \url{https://doi.org/10.1063/1.473029}.

{[}20{]} E. Nazockdast and J. F. Morris, ``Microstructural theory and
the rheology of concentrated colloidal suspensions,'' \emph{J. Fluid
Mech.}, vol. 713, pp.~420--452, 2012,
\url{https://doi.org/10.1017/jfm.2012.467}.

{[}21{]} J. Rotne and S. Prager, ``Variational treatment of hydrodynamic
interaction in polymers,'' \emph{J. Chem. Phys.}, vol. 50, no. 11,
pp.~4831--4837, 1969, \url{https://doi.org/10.1063/1.1670977}.

{[}22{]} H. Yamakawa, ``Transport properties of polymer chains in dilute
solution: Hydrodynamic interaction,'' \emph{J. Chem. Phys.}, vol. 53,
no. 1, pp.~436--443, 1970, \url{https://doi.org/10.1063/1.1673799}.

{[}23{]} A. K. Townsend, ``Generating, from scratch, the near-field
asymptotic forms of scalar resistance functions for two unequal rigid
spheres in low Reynolds number flow,'' \emph{Phys. Fluids}, vol. 35, no.
12, 2023, Art. no. 127126, \url{https://doi.org/10.1063/5.0175697}.

{[}24{]} R. Becker and R. Rannacher, ``An optimal control approach to a
posteriori error estimation in finite element methods,'' \emph{Acta
Numerica}, vol. 10, pp.~1--102, 2001,
\url{https://doi.org/10.1017/S0962492901000010}.

\end{document}


\maketitle

Numbers in brackets refer to the reference list of the main text, and
{[}S1{]}, {[}S2{]}, {[}S3{]} to the list at the end of this supplement.
Notation follows the main text: \(a\) and \(b\) are the hydrodynamic and
excluded-volume radii, \(\xi=a/b\), lengths are in units of \(b\) and
times in units of \(b^2/D_0\).

\section{S1. Superposition value and correction
energy}\label{s1.-superposition-value-and-correction-energy}

This section derives Eqs.~(9) and (10) of the main text and lists the
conditions that their physical use requires.

\subsection{S1.1 Three-particle
problem}\label{s1.1-three-particle-problem}

Let \(\mathbf x_1,\mathbf x_2,\mathbf x_3\) be the particle positions
and
\(\mathbf U(\mathbf x)=\mathbf u^\infty(b\mathbf x)/(\dot\gamma b)=y\,\mathbf e_x\)
the scaled imposed flow. In units of the mobility of an isolated sphere,
the mobility tensors are \[
\mathbf D_{ii}=\mathbf I,\qquad \mathbf D_{ij}=\xi\,\mathbf T(\mathbf x_j-\mathbf x_i)\quad(i\ne j),\qquad
\mathbf T(\mathbf x)=\frac{3}{4|\mathbf x|}\left(\mathbf I+\frac{\mathbf x\mathbf x}{|\mathbf x|^2}\right).\tag{S1}
\] The Oseen tensor \(\mathbf T\) is symmetric, even and
divergence-free. The steady three-particle distribution function \(g_3\)
satisfies \[
\sum_i\nabla_i\cdot\Big[\mathrm{Pe}\,\mathbf U(\mathbf x_i)g_3-\sum_j\mathbf D_{ij}\cdot\nabla_jg_3\Big]=0\tag{S2}
\] in the domain \(\Omega\) in which all three separations exceed 2. The
relative probability flux normal to each contact is zero, and
\(g_3\to1\) when all separations are large. With
\(g_3=1+\mathrm{Pe}\,\Psi+O(\mathrm{Pe}^2)\), the first-order problem is
\[
\sum_{i,j}\nabla_i\cdot(\mathbf D_{ij}\cdot\nabla_j\Psi)=0,\qquad
B_{ij}\Psi\equiv\mathbf n\cdot\sum_k(\mathbf D_{jk}-\mathbf D_{ik})\cdot\nabla_k\Psi=2n_xn_y\ \text{ at }\ \mathbf x_j-\mathbf x_i=2\mathbf n,\tag{S3}
\] where \(\mathbf n\) is the unit vector from sphere \(i\) to sphere
\(j\) at contact.

\subsection{S1.2 Superposed pair
responses}\label{s1.2-superposed-pair-responses}

For an isolated pair with separation
\(\mathbf r=\mathbf x_2-\mathbf x_1\), the relative diffusivity is
\(\mathbf D_{\rm rel}(\mathbf r)=2[\mathbf I-\xi\mathbf T(\mathbf r)]\).
Its components along and normal to \(\hat{\mathbf r}\) are \(2G\) and
\(2H\), with \(G=1-3\xi/(2r)\) and \(H=1-3\xi/(4r)\). The pair response
is \(\psi_\xi(\mathbf r)=F_\xi(r)\,\hat r_x\hat r_y\), where \[
(r^2GF_\xi')'-6HF_\xi=0,\qquad G(2)F_\xi'(2)=1,\qquad F_\xi\to0\ \text{ as }\ r\to\infty.\tag{S4}
\] The expansion \(F_\xi=F_0+\xi F_1+\xi^2F_2+\cdots\) has the
coefficients \[
F_0=-\frac{16}{3r^3},\qquad F_1=\frac{4(r-6)}{3r^4},\qquad F_2=\frac{13r^2+84r-468}{42r^5}.\tag{S5}
\] The superposed response of three particles is \[
\Psi_{\rm sup}=\psi_\xi(\mathbf r)+\psi_\xi(\mathbf s)+\psi_\xi(\mathbf t),\qquad
\mathbf r=\mathbf x_2-\mathbf x_1,\quad \mathbf s=\mathbf x_3-\mathbf x_1,\quad \mathbf t=\mathbf x_3-\mathbf x_2.\tag{S6}
\] At \(\xi=0\), the fields \(\psi_\xi\), \(\Psi\) and
\(\Psi_{\rm sup}\) reduce to \(\psi_2\), \(\psi_3\) and \(\psi_3^K\) of
Ref.~{[}9, Table~1{]}. For any \(\xi\), \(\Psi_{\rm sup}\) satisfies the
first of Eqs.~(S3) exactly. Each term obeys the pair equation, and the
flux that a pair term drives on the remaining sphere has zero
divergence, since \(\nabla\cdot\mathbf T=0\). On the contact of spheres
1 and 2, where \(\mathbf r=2\mathbf n\), the superposed response leaves
the flux error \[
\begin{aligned}
e_\xi\equiv B_{12}\Psi_{\rm sup}-2n_xn_y&=\Big(1-\frac{3\xi}{4}\Big)\mathbf n\cdot[\nabla\psi_\xi(\mathbf s)-\nabla\psi_\xi(\mathbf t)]+\xi\,\mathbf m\cdot[\nabla\psi_\xi(\mathbf s)+\nabla\psi_\xi(\mathbf t)],\\
\mathbf m&=[\mathbf T(\mathbf t)-\mathbf T(\mathbf s)]\cdot\mathbf n.
\end{aligned}\tag{S7}
\] Let \(\psi_k=F_k\hat r_x\hat r_y\), and let \(\boldsymbol\Delta_k\)
and \(\boldsymbol\Sigma_k\) be the difference and the sum of
\(\nabla\psi_k\) at \(\mathbf s\) and \(\mathbf t\). The expansion
\(e_\xi=e_0+\xi e_1+\xi^2e_2+\cdots\) then has \[
e_0=\mathbf n\cdot\boldsymbol\Delta_0,\qquad
e_k=\mathbf n\cdot\Big(\boldsymbol\Delta_k-\frac34\boldsymbol\Delta_{k-1}\Big)+\mathbf m\cdot\boldsymbol\Sigma_{k-1}\quad(k\ge1).\tag{S8}
\] The constant term \(e_0\) is the full flux error \(e\) in Ref.~{[}9,
Eq.~(13){]}. Each \(e_k\) decays as \(s^{-5}\) when the third sphere
moves away.

\subsection{S1.3 Correction field and its
energy}\label{s1.3-correction-field-and-its-energy}

With \(dX=d^3r\,d^3s\), we define for two fields \(f\) and \(v\) \[
\begin{aligned}
\mathcal D_\xi[f,v]&=\int_\Omega\sum_{i,j}\nabla_if\cdot\mathbf D_{ij}\cdot\nabla_jv\,dX=\mathcal D_0[f,v]+\xi\mathcal D_1[f,v],\\
\langle f,v\rangle&=\oint_{r=2}dS_r\int d^3s\,f\,v,
\end{aligned}\tag{S9}
\] where the second integral covers the positions of sphere 3 outside
both excluded spheres. The correction \(\chi=\Psi-\Psi_{\rm sup}\)
satisfies the first of Eqs.~(S3) and \(B_{ij}\chi=-e_\xi\) on each
contact. Following Ref.~{[}9{]}, we define the weak solution \(\chi_w\)
by \[
\mathcal D_\xi[\chi_w,v]=3\langle v,e_\xi\rangle\tag{S10}
\] for every permutation-symmetric field \(v\) of finite energy. The
factor 3 counts the contacts, which contribute equally by symmetry.
Equation~(S10) is the stationarity condition of \[
\Theta(\xi)=K\max_f\Big\{\langle f,e_\xi\rangle-\frac16\mathcal D_\xi[f,f]\Big\}=\frac K2\langle\chi_w,e_\xi\rangle=\frac K6\mathcal D_\xi[\chi_w,\chi_w],\qquad K=\frac{81}{32\pi^2}.\tag{S11}
\] The largest eigenvalue of \(\xi\mathbf T(\mathbf x)\) is
\(3\xi/(2|\mathbf x|)\le3\xi/4\) in \(\Omega\), and each sphere couples
to two others. Therefore \[
\big|\mathcal D_1[f,f]\big|\le\frac32\,\mathcal D_0[f,f],\qquad \mathcal D_\xi[f,f]\ge\Big(1-\frac{3\xi}{2}\Big)\mathcal D_0[f,f].\tag{S12}
\] For \(\xi<2/3\) the form is positive and equivalent to
\(\mathcal D_0\). The source \(e_\xi\) decays fast enough to be a
bounded functional on the energy space of Ref.~{[}9{]}, so Eq.~(S10) has
a unique solution in that space. The form and the source are analytic in
\(\xi\) near zero, and so is \(\Theta\).

\subsection{S1.4 Pair distribution at first order in
concentration}\label{s1.4-pair-distribution-at-first-order-in-concentration}

Let \(g=g_2+(3\phi_b/4\pi)h+O(\phi_b^2)\) be the pair distribution
function of the suspension, where \(g_2\) describes an isolated pair and
\(3\phi_b/4\pi\) is the number density in units of \(b^{-3}\). The
equation for \(h\) follows by integrating Eq.~(S2) over \(\mathbf x_3\)
at fixed \(\mathbf x_1\) and \(\mathbf x_2\). The spheres excluded to
\(\mathbf x_3\) move with \(\mathbf x_1\) and \(\mathbf x_2\), which
gives surface integrals over the contacts of sphere 3 with spheres 1 and
2. The term with \(\nabla_3g_3\) also reduces to these surface
integrals, since \(\nabla\cdot\mathbf T=0\). The two contacts contribute
equally by particle exchange and inversion. The result is \[
\begin{aligned}
\nabla\cdot(\mathbf D_{\rm rel}\cdot\nabla h)-\mathrm{Pe}\,\mathbf U\cdot\nabla h&=-2\nabla\cdot\mathbf Q&&(r>2),\\
\hat{\mathbf r}\cdot\mathbf D_{\rm rel}\cdot\nabla h&=\mathrm{Pe}\,(\mathbf U\cdot\hat{\mathbf r})h-2\hat{\mathbf r}\cdot\mathbf Q&&(r=2),
\end{aligned}\tag{S13}
\] with \[
\mathbf Q(\mathbf r)=-4\oint_{|2\mathbf n-\mathbf r|>2}\mathbf C\cdot\mathbf n\,g_3\,d\Omega,\qquad
\mathbf C=\mathbf I-\xi\mathbf T(\mathbf r)+\xi\mathbf T(2\mathbf n-\mathbf r)-\xi\mathbf T(2\mathbf n).\tag{S14}
\] Here sphere 3 touches sphere 1 at
\(\mathbf x_3=\mathbf x_1+2\mathbf n\), and \(g_3\) is evaluated in that
configuration. The surface integrals at large \(|\mathbf x_3|\) vanish
at first order in \(\mathrm{Pe}\) if \(\Psi-\psi_\xi(\mathbf r)\) and
its gradients with respect to \(\mathbf x_1\) and \(\mathbf x_2\) decay
faster than \(|\mathbf x_3|^{-1}\), and its gradient with respect to
\(\mathbf x_3\) decays faster than \(|\mathbf x_3|^{-2}\). The part
\(\psi_\xi(\mathbf r)\) does not contribute, since the flux of
\(\mathbf T\) through a closed surface is zero.

Equations~(S13) remain valid when a constant multiple of \(g_2\) is
added to \(h\). The integral of \(g_3\) over \(\mathbf x_3\) contains
such multiples: one is proportional to the volume of the system, and
another comes from the volume excluded by two distant spheres. The
normalization \(g\to1\) at large separation removes them. It requires
\(h\to0\) as \(r\to\infty\), which completes Eqs.~(S13).

We expand \(h=h_0+\mathrm{Pe}\,h_1+\cdots\) and
\(\mathbf Q=\mathbf Q_0+\mathrm{Pe}\,\mathbf Q_1+\cdots\). At rest
\(g_3=1\). For a constant vector \(\mathbf c\), the flux of
\(\mathbf T(\mathbf x-\mathbf r)\cdot\mathbf c\) out of the union of the
two excluded spheres centered at \(0\) and \(\mathbf r\) is zero. The
inversion \(\mathbf x\to\mathbf r-\mathbf x\) exchanges the accessible
parts of the two surfaces, which gives \[
\oint_{|2\mathbf n-\mathbf r|>2}[\mathbf T(2\mathbf n-\mathbf r)-\mathbf T(2\mathbf n)]\cdot\mathbf n\,d\Omega=0,\qquad
\mathbf Q_0=4\pi G(r)\Big(1-\frac{r^2}{16}\Big)\hat{\mathbf r}\quad(2<r<4),\tag{S15}
\] and \(\mathbf Q_0=0\) for \(r>4\). Equation~(S13) then has the
solution \(h_0=(\pi/12)(8+r)(4-r)^2\) for \(r<4\) and \(h_0=0\) beyond.
This is the overlap volume of the two excluded spheres. It does not
depend on \(\xi\), as required: hydrodynamic coupling leaves the
equilibrium distribution unchanged.

\subsection{S1.5 Reduction of the contact
stress}\label{s1.5-reduction-of-the-contact-stress}

\setlength{\abovedisplayskip}{5pt}
\setlength{\belowdisplayskip}{5pt}

By Eq.~(2) of the main text, the third-order coefficient is \[
c_3(\xi)=-\frac{81}{8\pi^2}J,\qquad J=\oint n_xn_y\,h_1(2\mathbf n)\,d\Omega.\tag{S16}
\] Let \(w\) solve the adjoint problem
\(\nabla\cdot(\mathbf D_{\rm rel}\cdot\nabla w)+\mathrm{Pe}\,\mathbf U\cdot\nabla w=0\)
for \(r>2\), with
\(\hat{\mathbf r}\cdot\mathbf D_{\rm rel}\cdot\nabla w=\frac14\hat r_x\hat r_y\)
at \(r=2\) and \(w\to0\) at large \(r\). Then
\(w=w_0+\mathrm{Pe}\,w_1+\cdots\) with \(w_0=\psi_\xi/8\). Green's
identity for \(h\) and \(w\) in \(2<r<R\) gives, at first order in
\(\mathrm{Pe}\) and for \(R>4\), \[
\begin{aligned}
J&=2\int\mathbf Q_1\cdot\nabla w_0\,d^3r+2\int\mathbf Q_0\cdot\nabla w_1\,d^3r-B_R,\\
B_R&=\oint_{r=R}\big[w_0\hat{\mathbf r}\cdot\mathbf D_{\rm rel}\cdot\nabla h_1-h_1\hat{\mathbf r}\cdot\mathbf D_{\rm rel}\cdot\nabla w_0+2w_0\hat{\mathbf r}\cdot\mathbf Q_1\big]dS.
\end{aligned}\tag{S17}
\] Since \(w_0=O(r^{-3})\), \(B_R\to0\) as \(R\to\infty\) if
\(h_1=o(r^2)\), \(\nabla h_1=o(r)\) and \(\mathbf Q_1=o(r)\).

The first integral in Eq.~(S17) is the response of third spheres in
contact with the pair. With
\(\mathbf Q_1=-4\oint\mathbf C\cdot\mathbf n\,\Psi\,d\Omega\), it
contains
\(\mathbf n\cdot\mathbf C\cdot\nabla\psi_\xi(\mathbf r)=B_{13}\psi_\xi(\mathbf x_2-\mathbf x_1)\).
This quantity and the corresponding term for the pair 23 add up to the
flux error on contact 13, and exchange of spheres 1 and 3 makes their
pairings with \(\Psi\) equal. The first integral therefore equals
\(-\frac18\langle\Psi,e_\xi\rangle\).

In the second integral \(\mathbf Q_0\) is radial, so only the average
\(\bar w_1\) of \(w_1\) over orientations contributes. Averaging the
adjoint equation at first order in \(\mathrm{Pe}\) gives
\(r^2G\bar w_1'=-[r^3F_\xi(r)-8F_\xi(2)]/240\). Equation~(S16) then
becomes \[
c_3=\frac K2\langle\Psi,e_\xi\rangle+c_3^{\rm eq},\qquad
c_3^{\rm eq}(\xi)=\frac{27}{20}\int_2^4\Big(1-\frac{r^2}{16}\Big)\big[r^3F_\xi(r)-8F_\xi(2)\big]dr.\tag{S18}
\] We call \(c_3^{\rm eq}\) the joint-equilibrium term. It is the whole
coefficient if third spheres in contact with a pair keep their
equilibrium distribution (\(\mathbf Q_1=0\)), and it vanishes at
\(\xi=0\), where \(r^3F_0\) is constant. Under conditions (i) and (ii)
of Sec.~S1.7, we can substitute \(\Psi=\Psi_{\rm sup}+\chi_w\) in
Eq.~(S18). Equation~(S11) then gives Eq.~(9) of the main text, \[
c_3=c_3^{\rm sup}+\Theta,\qquad c_3^{\rm sup}=\frac K2\langle\Psi_{\rm sup},e_\xi\rangle+c_3^{\rm eq}.\tag{S19}
\] The coefficient \(c_3^{\rm sup}\) is the value obtained when \(g_3\)
in Eq.~(S14) is replaced by the product of the three pair distributions.
Inserted directly in the contact stress, this product gives only
\(c_3^{\rm eq}\). At \(\xi=0\), Eqs.~(S18) and (S19) reduce to the
representation of Ref.~{[}9{]}.

\setlength{\abovedisplayskip}{10pt plus 2pt minus 5pt}
\setlength{\belowdisplayskip}{10pt plus 2pt minus 5pt}

\subsection{S1.6 Exact expansion of the superposition
value}\label{s1.6-exact-expansion-of-the-superposition-value}

On the contact of spheres 1 and 2, let \(\mathbf r=2\mathbf n\),
\(\mathbf s=s\mathbf u\) and
\(\mathbf t=t\mathbf v=\mathbf s-2\mathbf n\), where \(\mathbf u\) and
\(\mathbf v\) are unit vectors. The three scalar products are \[
\mu=\mathbf n\cdot\mathbf u=\frac{s^2+4-t^2}{4s},\qquad
\mathbf n\cdot\mathbf v=\frac{s^2-4-t^2}{4t},\qquad
\mathbf u\cdot\mathbf v=\frac{s^2+t^2-4}{2st}.
\] Both \(s\) and \(t\) must be at least 2. At fixed \(s\), the range of
\(\mu\) is \([-1,\min(1,s/4)]\) and \(d\mu=-t\,dt/(2s)\). Write an
overbar for the normalized average over rotations of the triangle at
fixed \(s,t\). The surface element \(4\,d\Omega_{\mathbf n}\) and the
volume element \(s^2\,ds\,d\mu\,d\varphi\), with \(\varphi\) the azimuth
about \(\mathbf n\), give a factor \(4(4\pi)(2\pi)\) before the change
of variable. Thus Eq.~(S9) gives \[
\frac K2\langle f,e_\xi\rangle
=\frac{81}{4}\int_2^\infty ds\int_{\max(2,s-2)}^{s+2}dt\,st\,\overline{f e_\xi}.
\]

To take the average, put
\(\mathbf E=(\mathbf e_x\mathbf e_y+\mathbf e_y\mathbf e_x)/2\). For a
unit vector \(\mathbf p\) and a direction \(\mathbf w\), the response
\(\psi_j(d\mathbf p)=F_j(d)\,\mathbf E:\mathbf p\mathbf p\) has
derivative \[
\mathbf w\cdot\nabla\psi_j(d\mathbf p)
=\left(F'_j(d)-\frac{2F_j(d)}d\right)(\mathbf w\cdot\mathbf p)\,\mathbf E:\mathbf p\mathbf p
+\frac{2F_j(d)}d\,\mathbf E:\mathbf w\mathbf p.
\] Averaging the tensor product of \(\mathbf E\) with itself gives a
multiple of the projector onto symmetric traceless tensors. This space
has dimension five and \(\mathbf E:\mathbf E=1/2\), so the multiple is
\(1/10\). For any four vectors rotating with the triangle, \[
\overline{(\mathbf E:\mathbf a\mathbf b)(\mathbf E:\mathbf c\mathbf d)}
=\frac{(\mathbf a\cdot\mathbf c)(\mathbf b\cdot\mathbf d)
+(\mathbf a\cdot\mathbf d)(\mathbf b\cdot\mathbf c)
-\tfrac23(\mathbf a\cdot\mathbf b)(\mathbf c\cdot\mathbf d)}{20}.
\]

For the first two rows of Table~S1 take \(f_j=\psi_j(\mathbf r)\) and
\(f_j=\psi_j(\mathbf s)+\psi_j(\mathbf t)\), respectively. At order
\(q\) the average is \(\sum_{j=0}^q\overline{f_j e_{q-j}}\).
Substitution of Eqs.~(S5), (S7) and (S8) gives a sum of powers of \(s\)
and \(t\) with integer exponents. Integrate each power of \(t\) first,
using \(\ln t\) for the primitive of \(1/t\). The lower limit is 2 for
\(2\le s\le4\) and \(s-2\) for \(s>4\). Combine the endpoint terms
before taking the upper limit in \(s\) to infinity. The integral over
\(t\) is \(O(s^{-3})\) or smaller since \(e_j=O(s^{-5})\).

For example, at order zero in the first row, interchange of spheres 1
and 2 makes the two gradient contributions equal after integration. The
average of \(\psi_0(\mathbf r)\,\mathbf n\cdot\nabla\psi_0(\mathbf s)\)
is \(F_0(2)F_0(s)(3\mu-5\mu^3)/(10s)\). It is odd in \(\mu\), so the
full angular interval at \(s\ge4\) contributes zero. Including both
gradients gives \[
\frac K2\langle\psi_0(\mathbf r),e_0\rangle
=\frac{144}{5}\int_2^4\frac{ds}{s^2}\int_{-1}^{s/4}(3\mu-5\mu^3)\,d\mu
=\frac{39}{40}.
\] For the third row, the successive coefficients of
\(r^3F_\xi(r)-8F_\xi(2)\) in Eq.~(S18) are \(0\), \(4-8/r\) and
\((75+84/r-468/r^2)/42\). For instance, the linear coefficient of
\(c_3^{\rm eq}\) is \[
\frac{27}{20}\int_2^4\left(1-\frac{r^2}{16}\right)\left(4-\frac8r\right)dr
=\frac{171}{20}-\frac{54}{5}\ln2.
\] At zero coupling the first two rows cancel and the third vanishes.
Coupling removes both cancellations. Direct quadrature reproduces the
entries to within \(1.1\times10^{-13}\).

\renewcommand{\arraystretch}{1.3}

\begin{table}[!htbp]
\centering
\caption{Exact contributions to the expansion
\(c_3^{\rm sup}=s_1\xi+s_2\xi^2+O(\xi^3)\).}
\begin{tabular}{@{}
  >{\raggedright\arraybackslash}p{(\linewidth - 6\tabcolsep) * \real{0.4343}}
  >{\centering\arraybackslash}p{(\linewidth - 6\tabcolsep) * \real{0.1212}}
  >{\centering\arraybackslash}p{(\linewidth - 6\tabcolsep) * \real{0.2222}}
  >{\centering\arraybackslash}p{(\linewidth - 6\tabcolsep) * \real{0.2222}}@{}}
\toprule\noalign{}
\begin{minipage}[b]{\linewidth}\raggedright
Part
\end{minipage} & \begin{minipage}[b]{\linewidth}\centering
\(\xi^0\)
\end{minipage} & \begin{minipage}[b]{\linewidth}\centering
\(\xi^1\)
\end{minipage} & \begin{minipage}[b]{\linewidth}\centering
\(\xi^2\)
\end{minipage} \\
\midrule\noalign{}
Contacting pair, \(\tfrac K2\langle\psi_\xi(\mathbf r),e_\xi\rangle\) &
\(\tfrac{39}{40}\) & \(\tfrac{9}{5}\ln2-\tfrac{10803}{5600}\) &
\(\tfrac{9}{20}\ln2-\tfrac{27387}{22400}\) \\
& 0.9750000 & \(-0.6814422\) & \(-0.9107177\) \\
Other two pairs,
\(\tfrac K2\langle\psi_\xi(\mathbf s)+\psi_\xi(\mathbf t),e_\xi\rangle\)
& \(-\tfrac{39}{40}\) & \(\tfrac{5877}{800}-9\ln2\) &
\(\tfrac{45}{4}\ln2-\tfrac{636717}{89600}\) \\
& \(-0.9750000\) & 1.1079254 & 0.6916893 \\
Joint-equilibrium term, \(c_3^{\rm eq}\) & \(0\) &
\(\tfrac{171}{20}-\tfrac{54}{5}\ln2\) &
\(\tfrac{27}{10}\ln2-\tfrac{99}{112}\) \\
& & 1.0640104 & 0.9875688 \\
Sum, \(c_3^{\rm sup}\) & \(0\) & \(\tfrac{9777}{700}-18\ln2\) &
\(\tfrac{72}{5}\ln2-\tfrac{165093}{17920}\) \\
& & 1.4904936071 & 0.7685403822 \\
\bottomrule
\end{tabular}
\end{table}

\renewcommand{\arraystretch}{1.08}

A second evaluation of \(c_3^{\rm sup}\) does not use the pair equation
(S13). It evaluates the variational functional of the full three-sphere
problem for the superposed response, subtracts the contributions of the
three isolated pairs, and uses its own numerical solution of Eq.~(S4)
without expansion in \(\xi\). The two evaluations agree within
\(2\times10^{-12}\) at 16 values of \(\xi\) from 0 to 0.3. This
comparison tests \(c_3^{\rm sup}\) and does not involve \(\chi\). At
\(\xi=0.2\) both evaluations give \(c_3^{\rm sup}=0.3311\), and the
expansion through second order gives 0.3288.

\subsection{S1.7 Conditions}\label{s1.7-conditions}

In the Oseen model, Eqs.~(S18) and (S19) require conditions (i) and
(ii). To identify \(k_1\) and \(k_2\) with the coefficients of the
contact-force viscosity, we also need (iii) (Table~S2).

\begin{enumerate}
\def\labelenumi{(\roman{enumi})}
\item
  The first-order response exists, and the physical correction \(\chi\)
  equals the finite-energy solution \(\chi_w\) of Eq.~(S10).
\item
  The boundary terms at large separation vanish, for which the
  conditions stated after Eqs.~(S14) and (S17) are sufficient.
\item
  The Oseen mobility determines the contact-force coefficient through
  second order in \(\xi\).
\end{enumerate}

At \(\xi=0\), Proposition~1 in Ref.~{[}9{]} assumes (i) and the
vanishing of the pair-adjoint boundary term \(B_R\) in Eq.~(S17) as
\(R\to\infty\). Here (ii) also covers the boundary terms in the
derivation of Eq.~(S14). We assume (i) and (ii) at weak coupling.
Condition (iii) follows from the order of the omitted terms (main text,
Sec.~2.1) and is tested for the pair coefficient in Sec.~S2.

\begin{table}[!htbp]
\centering
\caption{Results and the conditions that they require.}
\begin{tabular}{@{}
  >{\raggedright\arraybackslash}p{(\linewidth - 2\tabcolsep) * \real{0.7849}}
  >{\raggedright\arraybackslash}p{(\linewidth - 2\tabcolsep) * \real{0.2151}}@{}}
\toprule\noalign{}
\begin{minipage}[b]{\linewidth}\raggedright
Result
\end{minipage} & \begin{minipage}[b]{\linewidth}\raggedright
Conditions
\end{minipage} \\
\midrule\noalign{}
\(\Theta(\xi)\) as defined by Eq.~(S11), its Taylor coefficients and
their error bounds & none \\
Exact coefficients \(s_1\) and \(s_2\) of \(c_3^{\rm sup}\) & none \\
\(c_3=c_3^{\rm sup}+\Theta\) for the Oseen model & (i), (ii) \\
\(k_1\) and \(k_2\) as coefficients of the contact-force viscosity &
(i), (ii), (iii) \\
\bottomrule
\end{tabular}
\end{table}

\section{S2. Pair coefficient with complete two-sphere
functions}\label{s2.-pair-coefficient-with-complete-two-sphere-functions}

\textbf{Series.} Through second order, the coefficients in Eq.~(11) of
the main text follow from Eq.~(S5), since
\(c_2(\xi)/c_2(0)=F_\xi(2)/F_0(2)\). At third order the Oseen mobility
gives \(589/3584\) and the finite-size part of the
Rotne--Prager--Yamakawa mobility \(-1/32\). Stresslets enter twice: a
neighbor disturbs the imposed flow at contact, and contact forces induce
stresslets that add to the stress. The two contributions are equal by
reciprocity and amount to \(-5/8\) each. The first changes the pair
response at contact. The second multiplies the stress by \(1-A_c\).

Aslanis and de Graaf {[}8, Eqs.~(16) and (18)--(23){]} scale relative
diffusion by \(2D_0\), so \(\mathrm{Pe}_b=\mathrm{Pe}/2\). Their radial
variable \(\rho\) equals our \(r\), and their pair distortion is
\(f(r)=-2F_\xi^{\rm full}(r)\). With \(A_c=A(2/\xi)\), their
interparticle amplitude is \(\mathcal A_P=\xi c_2(\xi)\), where
\(c_2(\xi)=-\frac{18}{5}(1-A_c)F_\xi^{\rm full}(2)\). At \(b=a\),
\(A_c=1\) and this stress vanishes.

\textbf{Two-sphere functions.} The resistance matrix of two equal
spheres was assembled from the tabulated Lamb-solution scalars and
near-field forms of Townsend {[}23{]}, as distributed with the
accompanying Stokesian-dynamics code {[}S1{]}. It provides the mobility
functions, the hydrodynamic stress functions of Batchelor and Green
{[}S2{]} and the Brownian stress functions of Batchelor {[}1{]}. At
center separations up to \(2.02a\) the tables contain the near-field
forms, and beyond they contain the Lamb solution. For the axisymmetric
functions, the tables agree with an independent bispherical series to
\(10^{-8}\) at separations of \(2.5a\) and more and to
\(7\times10^{-6}\) at \(2.025a\). The near-field forms omit the term
linear in the gap and differ from the series by up to
\(2\times10^{-3}\). We add a correction proportional to the gap that
matches them to the tables at \(2.025a\), which reduces the difference
to \(2\times10^{-4}\). Without this correction the coefficients in the
first row of Table~S3 would be 5.0020 and 0.9127. Reciprocity holds to
\(2\times10^{-11}\), and the matrix is positive definite. The
transverse, torque and stresslet-coupling scalars are tested only
through the near-contact values below.

At center separations beyond \(4.5a\) we use the inverse of the
far-field multipole mobility. A correction matches it to the tables at
\(4.5a\) and decays as a power of the separation, with exponents fitted
between \(4.0a\) and \(4.5a\). Changing the exponents by one shifts the
hydrodynamic coefficient in Table~S3 by at most 0.008 and the Brownian
coefficient by at most \(6\times10^{-5}\).

\textbf{Near contact.} The coefficients of \(\phi_a^2\) at
\(b/a=1.00001\) agree with published values for hard spheres (Table~S3).
The exceptions are the two-decimal value 0.92 of Ref.~{[}4{]}, which is
0.007 higher, and the value 0.97 of Ref.~{[}1{]}, which was obtained
with approximate hydrodynamic functions.

\begin{table}[!htbp]
\centering
\caption{Pair coefficients of \(\phi_a^2\) for hard spheres at low shear
rate. The Brownian column includes the interparticle
force.}
\begin{tabular}{@{}
  >{\raggedright\arraybackslash}p{(\linewidth - 6\tabcolsep) * \real{0.4615}}
  >{\centering\arraybackslash}p{(\linewidth - 6\tabcolsep) * \real{0.1795}}
  >{\centering\arraybackslash}p{(\linewidth - 6\tabcolsep) * \real{0.1795}}
  >{\centering\arraybackslash}p{(\linewidth - 6\tabcolsep) * \real{0.1795}}@{}}
\toprule\noalign{}
\begin{minipage}[b]{\linewidth}\raggedright
Source
\end{minipage} & \begin{minipage}[b]{\linewidth}\centering
Hydrodynamic
\end{minipage} & \begin{minipage}[b]{\linewidth}\centering
Brownian
\end{minipage} & \begin{minipage}[b]{\linewidth}\centering
Total
\end{minipage} \\
\midrule\noalign{}
This work, \(b/a=1.00001\) & 5.0023 & 0.9129 & 5.9152 \\
Wajnryb and Dahler {[}3{]} & 5.0022 & 0.9125 & 5.9147 \\
Cichocki et al. {[}15{]} & 5.0023 & & \\
Aslanis and de Graaf {[}8{]} & 5.002 & 0.913 & \\
Cichocki and Felderhof {[}2{]} & 5.00 & 0.913 & \\
Bergenholtz et al. {[}4{]} & 5.00 & 0.92 & 5.92 \\
Batchelor {[}1{]} & & 0.97 & \\
\bottomrule
\end{tabular}
\end{table}

Two further calculations of the Brownian coefficient use separately
coded two-sphere functions, computed to order 600 from the recurrences
of Jeffrey and Onishi {[}S3{]} with the corrections and stresslet
functions of Townsend {[}23{]}. The series algorithm of Wajnryb and
Dahler {[}3, Sec. VI.B{]} extrapolates to values between 0.9124 and
0.9130. Inward integration from the far field converges linearly in the
smallest gap to 0.9128. Its mixing parameter, 8.9392, equals the value
of Ref.~{[}2{]}. With complete functions, the Brownian coefficient
approaches its limit linearly in \(b/a-1\), and the minimum separation
introduces no logarithmic divergence.

\textbf{Range of the expansion.} Complete two-sphere functions give the
errors of the series in Eq.~(11) of the main text (Table~S4). The pair
factor has its maximum near \(\xi=0.4\) and falls below 1 near
\(\xi=0.71\).

\begin{table}[!htbp]
\centering
\caption{Relative error of the pair series, compared with complete
two-sphere functions.}
\begin{tabular}{@{}cccc@{}}
\toprule\noalign{}
\(\xi\) & \(b/a\) & Through \(\xi^2\) (\%) & Through \(\xi^3\) (\%) \\
\midrule\noalign{}
0.05 & 20 & 0.014 & 0.00029 \\
0.1 & 10 & 0.11 & 0.0044 \\
0.2 & 5 & 0.88 & 0.064 \\
0.3 & 3.33 & 2.9 & 0.30 \\
0.4 & 2.5 & 7.0 & 0.87 \\
0.5 & 2 & 14 & 2.1 \\
0.7 & 1.43 & 47 & 9.2 \\
0.9 & 1.11 & 210 & 59 \\
\bottomrule
\end{tabular}
\end{table}

\textbf{Other stresses.} In units of \(\phi_a^2\) and for \(\xi\le0.3\),
the contact-force coefficient is \(2.4\xi^{-5}\) times the pair factor.
The hydrodynamic coefficient is \(5/2+(75/32)\xi^3\) to leading orders.
The Brownian coefficient here excludes the contact stress included in
the Brownian column of Table~S3. It is asymptotic to
\(\frac{15}{32}\xi\) as \(\xi\to0\) {[}8, Eq.~(37){]} and is close to
\(0.513\xi\) at \(\xi=0.3\). At this coupling the two stresses together
amount to about 0.24\% of the contact-force stress.

\section{S3. Variational calculation}\label{s3.-variational-calculation}

\textbf{Trial functions.} The trial fields are \[
f=\sum_{\rm pairs}W(\sigma_{ij};\sigma_{ik},\sigma_{jk})\,(\hat{\mathbf r}_{ij})_x(\hat{\mathbf r}_{ij})_y,\qquad \sigma_{ij}=\exp[-(r_{ij}-2)/\ell],\tag{S20}
\] where \(r_{ij}\) is the separation of spheres \(i\) and \(j\), and
\(k\) is the third sphere. The polynomial \(W\) is symmetric in its last
two arguments, has total degree \(P\) and contains only terms that
vanish when one sphere leaves the other two. At \(P=16\) there are 492
functions. An eigenvalue cutoff of \(10^{-12}\) for the Gram matrix
removes 3 of them at \(\ell=1.3\) and 12 at \(\ell=2.0\). Lowering the
cutoff to zero or raising it to \(10^{-9}\) changes \(c_3(0)\) at
\(\ell=2.0\) by at most \(1.3\times10^{-5}\) and leaves \(k_1\) at
0.4633. At \(\ell=1.3\) the largest change of \(c_3(0)\) is
\(1.1\times10^{-4}\), and \(k_1\) rises from 0.4635 to 0.4636.

\textbf{Quadrature.} The integrals use analytic gradients and a graded
rule with six Gauss points per panel in a box of radius 48. With exact
integrals, each variational value would be a lower bound on \(\Theta\).
With quadrature it is an estimate, so we required that \(c_3(0)\) stay
below the upper end of the published interval \([1.8266948,1.8267157]\)
of Ref.~{[}9{]}. Rules with five points per panel or with boxes of
radius 24 and 32 fail this requirement at \(\ell=2.0\), and the box of
radius 48 is too small for \(\ell=3\). Using seven points per panel
changes \(c_3(0)\) by \(5\times10^{-8}\) at \(\ell=2.0\). The agreement
with Ref.~{[}9{]} at \(\xi=0\) is therefore a consistency check and not
an independent confirmation.

\textbf{Convergence.} The estimates converge with increasing degree at
both scale lengths (Table~S5). The slope \(k_1\) is the ratio of two
estimates and has no one-sided property. It decreases with \(P\) in both
cases. At \(P=16\), \(c_3(0)\) lies \(2.7\times10^{-5}\) below the
published interval at \(\ell=2.0\) and \(2.1\times10^{-4}\) below it at
\(\ell=1.3\). The larger deficit at \(\ell=1.3\) is consistent with the
slightly larger value of \(k_1\).

\begin{table}[!htbp]
\centering
\caption{Variational estimates for increasing degree \(P\) at two scale
lengths.}
\begin{tabular}{@{}
  >{\centering\arraybackslash}p{(\linewidth - 14\tabcolsep) * \real{0.0769}}
  >{\centering\arraybackslash}p{(\linewidth - 14\tabcolsep) * \real{0.1319}}
  >{\centering\arraybackslash}p{(\linewidth - 14\tabcolsep) * \real{0.1319}}
  >{\centering\arraybackslash}p{(\linewidth - 14\tabcolsep) * \real{0.1319}}
  >{\centering\arraybackslash}p{(\linewidth - 14\tabcolsep) * \real{0.1319}}
  >{\centering\arraybackslash}p{(\linewidth - 14\tabcolsep) * \real{0.1319}}
  >{\centering\arraybackslash}p{(\linewidth - 14\tabcolsep) * \real{0.1319}}
  >{\centering\arraybackslash}p{(\linewidth - 14\tabcolsep) * \real{0.1319}}@{}}
\toprule\noalign{}
\begin{minipage}[b]{\linewidth}\centering
\(P\)
\end{minipage} & \begin{minipage}[b]{\linewidth}\centering
Functions
\end{minipage} & \begin{minipage}[b]{\linewidth}\centering
\(c_3(0)\), \(\ell=1.3\)
\end{minipage} & \begin{minipage}[b]{\linewidth}\centering
\(k_1\), \(\ell=1.3\)
\end{minipage} & \begin{minipage}[b]{\linewidth}\centering
\(k_2\), \(\ell=1.3\)
\end{minipage} & \begin{minipage}[b]{\linewidth}\centering
\(c_3(0)\), \(\ell=2.0\)
\end{minipage} & \begin{minipage}[b]{\linewidth}\centering
\(k_1\), \(\ell=2.0\)
\end{minipage} & \begin{minipage}[b]{\linewidth}\centering
\(k_2\), \(\ell=2.0\)
\end{minipage} \\
\midrule\noalign{}
6 & 37 & 1.798218 & 0.48302 & 0.09725 & 1.774605 & 0.49185 & 0.10284 \\
8 & 78 & 1.823554 & 0.46606 & 0.08803 & 1.816222 & 0.46962 & 0.09117 \\
10 & 140 & 1.825720 & 0.46427 & 0.08752 & 1.825588 & 0.46420 &
0.08769 \\
12 & 227 & 1.826252 & 0.46371 & 0.08745 & 1.826420 & 0.46357 &
0.08750 \\
14 & 343 & 1.826404 & 0.46355 & 0.08745 & 1.826625 & 0.46335 &
0.08747 \\
16 & 492 & 1.826481 & 0.46348 & 0.08745 & 1.826667 & 0.46330 &
0.08746 \\
\bottomrule
\end{tabular}
\end{table}

We estimated \(k_2\) from
\([c_3(\Delta)+c_3(-\Delta)-2c_3(0)]/[2\Delta^2 c_3(0)]\) with
\(\Delta=0.01\), re-optimizing at each point. A step of 0.03 changes it
by less than \(4\times10^{-5}\). For the first derivative we used a step
of 0.003. The centered difference of re-optimized values agrees with the
derivative of \(\Theta\) at fixed coefficients to \(3\times10^{-7}\), as
Eq.~(S11) requires.

\textbf{Parts of the slope.} The derivative of Eq.~(S11) at \(\xi=0\)
and Eq.~(S8) give \[
\Theta'(0)=K\langle\chi_0,\mathbf n\cdot\boldsymbol\Delta_1\rangle-\frac34K\langle\chi_0,e_0\rangle+K\langle\chi_0,\mathbf m\cdot\boldsymbol\Sigma_0\rangle-\frac K6\mathcal D_1[\chi_0,\chi_0],\tag{S21}
\] where \(\chi_0=\chi_w(0)\). The four terms are \(+1.632\),
\(-2.740\), \(-0.520\) and \(+0.984\). The second equals
\(-\frac32\Theta(0)\) by Eq.~(S11).

\textbf{Second set of trial functions.} Functions with algebraic decay
test the dependence on the trial space. They have the form of Eq.~(S20)
with \(\sigma_{ij}=(2/r_{ij})^q\) and are multiplied by
\((8/r_{12}r_{13}r_{23})^{(5-q)/2}\) and by a smooth window that ends at
separations of 24. With \(q=1\) and \(P=16\) they give
\(c_3(0)=1.826659\), \(k_1=0.46332\) and \(k_2=0.08745\). Four sets with
\(q\) between 0.5 and 2 give \(k_1\) between 0.46332 and 0.46343.

\textbf{Separately written program.} A second program was written from
the definitions in Ref.~{[}9{]} and shares no code with the variational
calculation. It uses automatic differentiation, its own quadrature and
the published lower and upper trial fields of Ref.~{[}9{]}. It
reproduces the published functionals of these fields to
\(3\times10^{-10}\) and \(10^{-10}\). The derivative of Eq.~(S11) then
gives \(\Theta'(0)=-0.644234\) and \(-0.644195\) for the two fields, and
\(k_1=0.46327\) and 0.46330.

\section{S4. Error bounds for the slope and the quadratic
coefficient}\label{s4.-error-bounds-for-the-slope-and-the-quadratic-coefficient}

The bounds apply to the Taylor coefficients of \(\Theta\) and need none
of the conditions in Table~S2. Let
\(\lVert v\rVert=\mathcal D_0[v,v]^{1/2}\). For a trial field \(f\) with
error \(\delta=\chi_0-f\), the residual is
\(\mathcal R_f(v)=3\langle v,e_0\rangle-\mathcal D_0[f,v]=\mathcal D_0[\delta,v]\).

\textbf{First order.} By stationarity,
\(\Theta'(0)/K=\langle\chi_0,e_1\rangle-\frac16\mathcal D_1[\chi_0,\chi_0]\).
Let \(p^*\) solve
\(\mathcal D_0[p^*,v]=3\langle v,e_1\rangle-\mathcal D_1[f,v]\) for all
\(v\), and let \(p\) be a computed approximation to it. Substitution of
\(\chi_0=f+\delta\) gives Eq.~(12) of the main text, \[
\frac{\Theta'(0)}{K}=\langle f,e_1\rangle-\frac{\mathcal D_1[f,f]}{6}+\frac{\mathcal R_f(p)}{3}+\frac{\mathcal D_0[p^*-p,\delta]}{3}-\frac{\mathcal D_1[\delta,\delta]}{6}.\tag{S22}
\] The first three terms are computed. With
\(\lVert\delta\rVert\le\varepsilon_f\),
\(\lVert p^*-p\rVert\le\varepsilon_p\) and Eq.~(S12), the last two are
at most \(\frac13\varepsilon_p\varepsilon_f+\frac14\varepsilon_f^2\) in
magnitude.

\textbf{Second order.} Let \(\chi_1=\chi_w'(0)\) and
\(\Theta_2=\Theta''(0)/2\). Then \[
\frac{\Theta_2}{K}=\langle\chi_0,e_2\rangle+\frac{\lVert\chi_1\rVert^2}{6},\qquad \mathcal D_0[\chi_1,v]=3\langle v,e_1\rangle-\mathcal D_1[\chi_0,v].\tag{S23}
\] Two more auxiliary fields are used. The field \(q\) approximates the
solution \(q^*\) of \(\mathcal D_0[q^*,v]=3\langle v,e_2\rangle\) with
error at most \(\varepsilon_q\), and \(z\) approximates the solution
\(z^*\) of \(\mathcal D_0[z^*,v]=\mathcal D_1[p,v]\) with error at most
\(\varepsilon_z\). With
\(\mathcal R_1(v)=3\langle v,e_1\rangle-\mathcal D_1[f,v]-\mathcal D_0[p,v]\),
the same substitution gives the estimate \[
\frac{\Theta_2}{K}\simeq\langle f,e_2\rangle+\frac{\mathcal R_f(q)}{3}+\frac{\lVert p\rVert^2+2\mathcal R_1(p)-2\mathcal R_f(z)}{6}.\tag{S24}
\] The exact value lies below the estimate by at most
\(\frac13(\varepsilon_q\varepsilon_f+\varepsilon_2)\) and above it by at
most
\(\frac13(\varepsilon_q\varepsilon_f+\varepsilon_2)+\frac16\varepsilon_p^2+\frac38\varepsilon_f^2\),
where
\(\varepsilon_2=\varepsilon_f\varepsilon_z+\frac32\varepsilon_f\varepsilon_p\).
The evaluations with the Hardy and trace inequality do not use \(z\).
They bound \(\mathcal D_1[\delta,p]\) directly by \(\varepsilon_f\)
times the norm of the mobility-weighted gradient of \(p\), which is
1.055 in evaluation~A and 1.056 in evaluation~B.

\textbf{Residual norms.} Integration by parts expresses each residual
through volume and contact densities. For \(\mathcal R_1\), \[
\begin{aligned}
\mathcal R_1(v)&=\int_\Omega\kappa_Vv\,dX+3\langle v,\kappa_S\rangle,\qquad
\kappa_V=\sum_i\nabla_i\cdot\boldsymbol{\mathcal J}_i,\qquad \kappa_S=e_1+\mathbf n\cdot(\boldsymbol{\mathcal J}_2-\boldsymbol{\mathcal J}_1),\\
\boldsymbol{\mathcal J}_i&=\nabla_ip+\sum_{j\ne i}\mathbf T(\mathbf x_j-\mathbf x_i)\cdot\nabla_jf.
\end{aligned}\tag{S25}
\] The norm of a residual,
\(\lVert\mathcal R\rVert_*=\sup_v|\mathcal R(v)|/\lVert v\rVert\),
equals the energy norm of the error of the corresponding field. Two
inequalities bound it from above.

The \emph{Hardy and trace inequality} {[}9, Supplement Sec.~S2.1{]}
holds for \(0<\tau<4\) with \(\varrho^2=(r^2+s^2+t^2)/3\): \[
\mathcal D_0[v,v]\ge6\tau\Big\langle v,\frac{v}{\varrho^2}\Big\rangle+\tau(4-\tau)\int_\Omega\frac{v^2}{\varrho^2}\,dX.\tag{S26}
\] The Cauchy--Schwarz inequality and minimization over \(\tau\) give \[
\lVert\mathcal R\rVert_*\le\frac14\Big[N_V+\sqrt{N_V^2+2N_S^2}\Big],\qquad N_V^2=\int_\Omega\varrho^2\kappa_V^2\,dX,\qquad N_S^2=3\langle\varrho^2\kappa_S,\kappa_S\rangle.\tag{S27}
\]

The \emph{ray inequality} {[}9, Supplement Sec.~S2.4{]} is sharper and
applies to fields of angular degree 2. It retains the energy along rays
of fixed triangle shape, on which the separations have the ratio
\(1:u:u'\) with \(1\le u\le u'\le1+u\). The shortest separation is
\(r_{\min}=2e^\lambda\) with \(\lambda\ge0\). A field of angular degree
2 is the contraction of the rate-of-strain tensor of the flow with a
symmetric traceless tensor that rotates with the triangle. For
\(r_{\min}^4\kappa_V\) this tensor is a sum
\(\sum_k\mathbf a_ke^{-\nu_k\lambda}\) on each ray, and for \(\kappa_S\)
it is \(\mathbf b\). The result is \[
\begin{aligned}
\lVert\mathcal R\rVert_*^2&\le\int d\zeta\,\frac{1+u^2+u'^2}{3}\bigg[\sum_{k,l}\mathbf a_k\!:\!\mathbf a_l\,I(\nu_k,\nu_l)+16\sum_k\frac{\mathbf a_k\!:\!\mathbf b}{(\omega+2)(\omega+\nu_k)}+\frac{64\,\mathbf b\!:\!\mathbf b}{\omega+2}\bigg],\\
I(\nu,\nu')&=\frac{\nu+\nu'+\omega+2}{(\nu+\nu')(\omega+\nu)(\omega+\nu')(\omega+2)},\qquad \omega=\sqrt{10},\qquad d\zeta=\frac{48\pi^2}{10}\,uu'\,du\,du'.
\end{aligned}\tag{S28}
\] The matrix \(I(\nu_k,\nu_l)\) is positive definite but
ill-conditioned. The sums are therefore evaluated directly, without
matrix inversion, in 50-digit arithmetic, with field amplitudes in
double precision.

\textbf{Fields.} The fields \(f\), \(p\), \(q\) and \(z\) are
combinations of the 500 functions of Ref.~{[}9{]}. Four slowly decaying
functions are omitted, as in the upper trial field of Ref.~{[}9{]},
since they make the integral \(N_V\) diverge. The auxiliary fields are
least-squares fits to the volume and contact residuals with the weights
of \(N_V\) and \(N_S\). The columns are scaled, and singular values
below a relative threshold are discarded, \(10^{-10}\) for \(q\) and
\(10^{-12}\) for the other fits. The fits need not minimize the
right-hand sides of Eqs.~(S27) and (S28), which are upper bounds for any
trial field.

\textbf{Two evaluations.} Evaluation~A uses the published interval for
\(\Theta(0)\). Its field \(f\) is the lower trial field of Ref.~{[}9{]},
with the four functions replaced by their energy projection onto the
others. The replacement lowers the functional in Eq.~(S11) by
\(2.2\times10^{-8}\). The norm \(\varepsilon_f\) follows from the
distance between this functional and the upper end of the interval.
Evaluation~B uses the formulation and the functions of Ref.~{[}9{]} but
none of its numerical results. Its field \(f\) is a least-squares fit of
the same kind to its own residual, and \(\varepsilon_f\) is computed
from that residual. The results of both evaluations are given in
Table~S6.

\begin{table}[!htbp]
\centering
\caption{Residual norms, rounded up, and bounds, rounded outward. The
last two rows give the common factor by which all residual norms would
have to increase before the upper end of the interval reached the pair
value.}
\begin{tabular}{@{}
  >{\raggedright\arraybackslash}p{(\linewidth - 8\tabcolsep) * \real{0.1429}}
  >{\centering\arraybackslash}p{(\linewidth - 8\tabcolsep) * \real{0.2143}}
  >{\centering\arraybackslash}p{(\linewidth - 8\tabcolsep) * \real{0.2143}}
  >{\centering\arraybackslash}p{(\linewidth - 8\tabcolsep) * \real{0.2143}}
  >{\centering\arraybackslash}p{(\linewidth - 8\tabcolsep) * \real{0.2143}}@{}}
\toprule\noalign{}
\begin{minipage}[b]{\linewidth}\raggedright
Quantity
\end{minipage} & \begin{minipage}[b]{\linewidth}\centering
A, ray
\end{minipage} & \begin{minipage}[b]{\linewidth}\centering
A, Hardy and trace
\end{minipage} & \begin{minipage}[b]{\linewidth}\centering
B, ray
\end{minipage} & \begin{minipage}[b]{\linewidth}\centering
B, Hardy and trace
\end{minipage} \\
\midrule\noalign{}
\(\varepsilon_f\) & 0.02213 & 0.02213 & 0.08595 & 0.1496 \\
\(\varepsilon_p\) & 0.07127 & 0.1529 & 0.06936 & 0.1526 \\
\(\varepsilon_q\) & 0.02281 & 0.03883 & 0.02281 & 0.03883 \\
\(\varepsilon_z\) & 0.02781 & & 0.02463 & \\
\(\Theta(0)\) & \([1.826694, 1.826716]\) & \([1.826694, 1.826716]\) &
\([1.826684, 1.827001]\) & \([1.826684, 1.827641]\) \\
\(\Theta'(0)\) & \([-0.64440, -0.64406]\) & \([-0.64456, -0.64391]\) &
\([-0.64521, -0.64324]\) & \([-0.64761, -0.64083]\) \\
\(\Theta_2\) & \([-0.60908, -0.60821]\) & \([-0.61128, -0.60522]\) &
\([-0.60988, -0.60673]\) & \([-0.62556, -0.58854]\) \\
\(c_3'(0)\) & \([0.84609, 0.84643]\) & \([0.84593, 0.84659]\) &
\([0.84528, 0.84726]\) & \([0.84288, 0.84966]\) \\
\(\tfrac12c_3''(0)\) & \([0.15946, 0.16033]\) & \([0.15726, 0.16332]\) &
\([0.15866, 0.16181]\) & \([0.14299, 0.18000]\) \\
\(k_1\) & \([0.46317, 0.46337]\) & \([0.46309, 0.46345]\) &
\([0.46266, 0.46382]\) & \([0.46118, 0.46514]\) \\
\(k_2\) & \([0.0872, 0.0878]\) & \([0.0860, 0.0895]\) &
\([0.0868, 0.0886]\) & \([0.0782, 0.0986]\) \\
Factor for \(k_1\) & 20.1 & 14.5 & 8.3 & 4.5 \\
Factor for \(k_2\) & 24.8 & 14.3 & 13.1 & 6.3 \\
\bottomrule
\end{tabular}
\end{table}

The central estimates of the two evaluations agree: \(\Theta'(0)\) is
\(-0.644234\) in A and \(-0.644225\) in B, and \(\Theta_2\) is
\(-0.60877\) and \(-0.60876\) in the evaluations with \(z\). Without the
auxiliary field \(p\), the half-width of the interval for \(k_1\) in
evaluation~A would be 0.0031 with the ray inequality and 0.011 with the
Hardy and trace inequality. With it the half-widths are 0.0001 and
0.0002. Polynomial fits of degree 5 to 7 to the variational values for
\(\xi\le0.3\) give \(\Theta_2\) between \(-0.6090\) and \(-0.6084\),
inside the interval of evaluation~A.

\textbf{Accuracy of the integrals.} The radial integrals are exact,
since their integrands are polynomials of degree at most 41 and the
Gauss--Legendre rules are exact to degree 47 or higher. The shape
integrals use three successively finer grids, and the last refinement
changes the norms by less than \(3\times10^{-8}\). A second mapping of
the shape variables agrees to \(2\times10^{-8}\). The published exact
integral of the upper trial field of Ref.~{[}9{]} is reproduced to
\(10^{-8}\). Evaluation of the integrand on Bernstein ellipses gives an
estimated truncation error below \(10^{-10}\) relative. Reordering the
functions changes the norms by at most \(4\times10^{-8}\). These are
numerical estimates in floating-point arithmetic, and no interval
arithmetic was used.

\section{S5. Closures}\label{s5.-closures}

A closure replaces \(\Psi\) in \(\mathbf Q_1\) by a weighted sum of pair
responses. With sphere 3 in contact with sphere 1, let \(\alpha_1\),
\(\alpha_2\) and \(\alpha_3\) be the weights of the responses of the
pair 12, whose distribution is sought, of the contacting pair 13 and of
the remaining pair 23. The derivation of Eq.~(S18) then gives \[
\begin{aligned}
c_3^{\rm cl}&=c_3^{\rm eq}+\alpha_1c_3^{(1)}+\alpha_2c_3^{(2)}+\alpha_3c_3^{(3)},\\
c_3^{(1)}&=K\langle\psi_{12},B_{13}\psi_{12}\rangle_{13},\quad
c_3^{(2)}=K\langle\psi_{13},B_{13}\psi_{12}\rangle_{13},\quad
c_3^{(3)}=K\langle\psi_{23},B_{13}\psi_{12}\rangle_{13},
\end{aligned}\tag{S29}
\] where \(\psi_{ij}=\psi_\xi(\mathbf x_j-\mathbf x_i)\) and the
integrals are over contact 13. The weights of the closures in Table~S7
are those of Ref.~{[}9, Table~3{]}. We keep them fixed as \(\xi\) varies
and use the contact stress in all cases. With
\(\alpha_1=\alpha_2=\alpha_3=1\), Eq.~(S29) gives \(c_3^{\rm sup}\).

\begin{table}[!htbp]
\centering
\caption{Expansion coefficients of the contributions in Eq.~(S29), of
five closures and of the present result (evaluation~A with the ray
inequality), and values of \(c_3\) at \(\xi=0.2\) through second
order.}
\begin{tabular}{@{}
  >{\raggedright\arraybackslash}p{(\linewidth - 10\tabcolsep) * \real{0.4486}}
  >{\centering\arraybackslash}p{(\linewidth - 10\tabcolsep) * \real{0.1402}}
  >{\centering\arraybackslash}p{(\linewidth - 10\tabcolsep) * \real{0.1028}}
  >{\centering\arraybackslash}p{(\linewidth - 10\tabcolsep) * \real{0.1028}}
  >{\centering\arraybackslash}p{(\linewidth - 10\tabcolsep) * \real{0.1028}}
  >{\centering\arraybackslash}p{(\linewidth - 10\tabcolsep) * \real{0.1028}}@{}}
\toprule\noalign{}
\begin{minipage}[b]{\linewidth}\raggedright
Contribution or closure
\end{minipage} & \begin{minipage}[b]{\linewidth}\centering
\((\alpha_1,\alpha_2,\alpha_3)\)
\end{minipage} & \begin{minipage}[b]{\linewidth}\centering
\(\xi^0\)
\end{minipage} & \begin{minipage}[b]{\linewidth}\centering
\(\xi^1\)
\end{minipage} & \begin{minipage}[b]{\linewidth}\centering
\(\xi^2\)
\end{minipage} & \begin{minipage}[b]{\linewidth}\centering
\(c_3(0.2)\)
\end{minipage} \\
\midrule\noalign{}
\(c_3^{(1)}\), pair whose distribution is sought & & 2.02500 & 0.72750 &
0.28262 & \\
\(c_3^{(2)}\), pair in contact with the third sphere & & 0.97500 &
\(-0.68144\) & \(-0.91072\) & \\
\(c_3^{(3)}\), remaining pair & & \(-3.00000\) & 0.38043 & 0.40907 & \\
\(c_3^{\rm eq}\), joint-equilibrium term & & 0 & 1.06401 & 0.98757 & \\
Superposition, hypernetted chain {[}10{]}, {[}19{]} & (1,1,1) & 0 &
1.49049 & 0.76854 & 0.33 \\
Third spheres in equilibrium & (0,0,0) & 0 & 1.06401 & 0.98757 & 0.25 \\
Russel--Gast {[}17{]} & (1,0,0) & 2.025 & 1.79151 & 1.27019 & 2.43 \\
S-PY and PYNEQ {[}18{]} & (1,0,1) & \(-0.975\) & 2.17194 & 1.67926 &
\(-0.47\) \\
Percus--Yevick, bare potential {[}19{]} & (0,1,1) & \(-2.025\) & 0.76299
& 0.48592 & \(-1.85\) \\
This work & & 1.8267 & 0.8463 & 0.1598 & 2.00 \\
\bottomrule
\end{tabular}
\end{table}

\section{S6. Cubic terms and range of the
expansion}\label{s6.-cubic-terms-and-range-of-the-expansion}

The cubic terms affect the comparison of the pair and three-body factors
at \(\xi=0.2\). Let \(C=c_3(0)\) and let \(k_3\) be the coefficient of
\(\xi^3\) in \(c_3(\xi)/C\). At fixed mean rate of strain we estimate
\(k_3\simeq+2.24\). This estimate assumes that conditions (i) and (ii)
of Sec.~S1.7 extend to third order. In particular, we identify the
physical correction with the finite-energy solution and assume that the
boundary terms in the distribution equations vanish at large separation.
We retain the contribution of the distant flow to the mean strain
separately.

\textbf{Effect of mobility at finite coupling.} With affine driving and
the direct contact-force virial, the Oseen and Rotne--Prager--Yamakawa
mobilities give the same expansion through second order. We compare the
variational ratios at \(P=16\) and \(\ell=2.0\) with the common
polynomial \(1+0.46327\xi+0.0875\xi^2\) (Table~S8). At the three largest
values of \(\xi\), division of the differences by \(\xi^3\) gives
\(-0.04\) to \(-0.03\) for the Oseen mobility and \(+0.01\) to \(+0.02\)
with the finite-size part. These quotients do not isolate a cubic
coefficient. They include higher orders and a small difference between
the common polynomial and the quadratic expansion in the finite trial
space.

\begin{table}[!htbp]
\centering
\caption{Difference between the variational ratio \(c_3(\xi)/c_3(0)\)
and the common quadratic polynomial, in units of
\(10^{-4}\).}
\begin{tabular}{@{}ccc@{}}
\toprule\noalign{}
\(\xi\) & Oseen mobility & With finite-size mobility correction \\
\midrule\noalign{}
0.1 & \(-0.3\) & 0.1 \\
0.2 & \(-2.7\) & 0.9 \\
0.3 & \(-10.3\) & 3.9 \\
0.4 & \(-27.6\) & 12.1 \\
\bottomrule
\end{tabular}
\end{table}

\textbf{Cubic mobility term.} We calculate the coefficient directly by
expanding the pair equation and the correction energy. In the
off-diagonal blocks of Eq.~(S1), replace \(\xi\mathbf T\) by
\(\xi\mathbf T+\xi^3\mathbf T_3\), where \[
\mathbf T_3(\mathbf r)=\frac{\mathbf I-3\hat{\mathbf r}\hat{\mathbf r}}{2r^3},\qquad
G=1-\frac{3\xi}{2r}+\frac{\xi^3}{r^3},\qquad
H=1-\frac{3\xi}{4r}-\frac{\xi^3}{2r^3}.
\] The coefficient of \(\xi^3\) in Eq.~(S4) satisfies \[
(r^2F_3')'-6F_3=\frac32(rF_2')'-\frac{9F_2}{2r}
-\left(\frac{F_0'}{r}\right)'-\frac{3F_0}{r^3},
\qquad F_3'(2)=\frac34F_2'(2)-\frac18F_0'(2).
\] The decaying solution splits into the Oseen part and the finite-size
increment, \[
F_3^{\rm O}=\frac{37}{336r^3}+\frac{13}{28r^4}+\frac{39}{14r^5}-\frac{429}{28r^6},
\qquad F_3-F_3^{\rm O}=-\frac{1}{3r^3}+\frac{4}{r^6}.
\] The angular cancellation in Eq.~(S15) also holds for \(\mathbf T_3\).
With \(x=\hat{\mathbf r}\cdot\mathbf n\) and
\(d=|2\mathbf n-\mathbf r|\), the radial projection of
\([\mathbf T_3(2\mathbf n-\mathbf r)-\mathbf T_3(2\mathbf n)]\cdot\mathbf n\)
is the derivative with respect to \(x\) of \((1-x^2)(d^{-3}-1/8)/2\).
This primitive vanishes at both angular limits.

Let \(\mathcal D_3\) be the contribution of \(\mathbf T_3\) to Eq.~(S9).
In Eq.~(S8) the cubic flux error becomes \[
e_3=\mathbf n\cdot\left(\boldsymbol\Delta_3-\frac34\boldsymbol\Delta_2+\frac18\boldsymbol\Delta_0\right)
+\mathbf m\cdot\boldsymbol\Sigma_2
+\mathbf n\cdot[\mathbf T_3(\mathbf t)-\mathbf T_3(\mathbf s)]\cdot\boldsymbol\Sigma_0 .
\] Write \(s_3\) and \(\Theta_3\) for the cubic coefficients of the two
terms in Eq.~(S19) with only the mobility changed. For \(s_3\) we
integrate \(\sum_{j=0}^3\overline{\Psi_{{\rm sup},j}e_{3-j}}\) as in
Sec.~S1.6 and use \(F_3\) in the joint-equilibrium term. Here
\(\Psi_{{\rm sup},j}\) denotes the coefficient of \(\xi^j\) in Eq.~(S6).
For the correction energy, insertion of
\(\chi_w=\sum_{j\ge0}\xi^j\chi_j\) in Eq.~(S11) cancels the terms in
\(\chi_2\) and \(\chi_3\) by stationarity at orders zero and one. This
leaves \[
\frac{\Theta_3}{K}=\langle\chi_0,e_3\rangle+\langle\chi_1,e_2\rangle
-\frac16\left(\mathcal D_1[\chi_1,\chi_1]+\mathcal D_3[\chi_0,\chi_0]\right).
\] At \(P=14\) and \(\ell=2.0\) we obtain \(s_3=-0.0821595\) and
\(\Theta_3=0.0905415\). We normalize all contributions by
\(C=1.82670525\), the midpoint of the interval in Ref.~{[}9{]}. The
Oseen mobility gives \(-0.02566\) and the finite-size increment gives
\(+0.03025\), leaving \((s_3+\Theta_3)/C=+0.00459\).

\textbf{Stresslets of the contacting spheres.} The leading velocity
disturbance at displacement \(\mathbf z\) from a force-free sphere in a
symmetric traceless strain \(\mathbf E^\infty\) is \[
\mathbf u'(\mathbf z)=-\frac52\xi^3
\frac{\mathbf z(\mathbf z\cdot\mathbf E^\infty\cdot\mathbf z)}{|\mathbf z|^5}.
\] At contact the normal component of
\(\mathbf u'(2\mathbf n)-\mathbf u'(-2\mathbf n)\) is \(-5\xi^3/8\)
times the affine normal velocity. This factor multiplies the driving
velocity on every contact. By reciprocity the stresslets induced by the
contact forces give the same change in the stress {[}1, Eqs.~(3.4) and
(3.5){]}. Both changes act on the zero-coupling coefficient, so their
contribution to \(k_3\) is \(-5/4\), as for the pair. The full cubic
coefficient for the pair is \(-4003/3584\simeq-1.117\) (Sec.~S2).

\textbf{Stresslet of sphere 3.} On contact 12 set
\(\mathbf E^\infty=\mathbf E\) for simple shear and use the vectors of
Eq.~(S6). The change in the normal relative velocity divided by
\(\xi^3\) is \[
w_3=\frac{\mathbf n\cdot[\mathbf u'(\mathbf s)-\mathbf u'(\mathbf t)]}{\xi^3}.
\] The odd symmetry of the disturbance gives
\(\mathbf u'(-\mathbf t)-\mathbf u'(-\mathbf s)=\mathbf u'(\mathbf s)-\mathbf u'(\mathbf t)\)
for the velocity of sphere 2 relative to sphere 1. Each disturbance has
zero divergence away from its source. At this order the driving term
therefore changes only on the contacts. Varying the driving velocity and
its reciprocal stress weight gives two equal terms. Each contact
integral carries the factor \(K/2\) of Eq.~(S18). With the measure of
Eq.~(S9) their sum contributes \[
T=-\frac K C\langle\Psi_0,w_3\rangle,\qquad
\Psi_0=\Psi_{{\rm sup},0}+\chi_0 .
\] For a unit vector \(\mathbf p\) fixed in the triangle, the angular
average needed for each term is \[
\overline{(\mathbf E:\mathbf p\mathbf p)w_3}
=\frac14\left[
\frac{\mathbf n\cdot\mathbf v}{t^2}\left((\mathbf p\cdot\mathbf v)^2-\frac13\right)
-\frac{\mu}{s^2}\left((\mathbf p\cdot\mathbf u)^2-\frac13\right)\right].
\] We integrate both velocities over the same ball \(s<R\) and take
\(R\to\infty\) after angular integration. The relative disturbance
decays as \(s^{-3}\), so separate cutoffs on the two velocities can
change the answer. With the common cutoff, the pair at contact
contributes \(-9/32\) to \(CT\), and the other two pairs together give
\(3-(9/2)\ln2\). The correction field adds \(1.962239\) at degree 14,
giving \(T=+0.85500\).

\textbf{Conversion to the mean rate of strain.} To relate the spherical
cutoff to the prescribed mean strain, first integrate the disturbance
over the entire ball of source positions \(\mathbf y\). The exclusions
around a given pair enter the local calculation above. For an interior
point \(\mathbf x\), write \(\mathbf x-\mathbf y=r\mathbf p\). The
radial weight cancels \(r^{-2}\) in the disturbance, and only the odd
part \(\mathbf p\cdot\mathbf x\) of the upper radial limit contributes.
The isotropic fourth moment gives \[
\int_{|\mathbf y|<R}\mathbf u'(\mathbf x-\mathbf y)\,d^3y
=-\frac52\xi^3\int\mathbf p(\mathbf p\cdot\mathbf E^\infty\cdot\mathbf p)(\mathbf p\cdot\mathbf x)\,d\Omega_{\mathbf p}
=-\frac{4\pi}{3}\xi^3\mathbf E^\infty\cdot\mathbf x .
\] Multiplying by the number density \(3\phi_b/(4\pi)\) gives
\(\langle\mathbf E\rangle=(1-\phi_a)\mathbf E^\infty\) to first order in
concentration {[}S2{]}, where \(\phi_a=\xi^3\phi_b\). At fixed mean
strain the driving flow thus acquires a factor \(1+\phi_a\). The
auxiliary flow in the reciprocal work identity has the same prescribed
mean strain and supplies the same factor. The change in the pair term at
the order of interest is \[
2\phi_a\,\xi c_2(0)\phi_b^2=2c_2(0)\xi^4\phi_b^3,\qquad
\Delta k_3=\frac{2c_2(0)}{C}=\frac{24}{5C}\simeq+2.62768 .
\] The two factors have a counterpart in the mixed term of Wajnryb and
Dahler {[}3, Eqs.~(5.28)--(5.30){]} for the full relaxation stress of
single-radius spheres. The conversion here applies to the common
spherical cutoff {[}3, Eqs.~(5.20)--(5.22){]}. A calculation at
prescribed mean strain already includes this conversion. Adding it again
would count it twice.

\textbf{Numerical sensitivity.} The four contributions give \[
k_3=\frac{s_3+\Theta_3}{C}-\frac54+T+\frac{24}{5C}
\simeq 0.00459-1.25000+0.85500+2.62768=2.23727 .
\] We used five trial spaces of Eq.~(S20) and repeated one calculation
on a second volume grid (Table~S9). The relative eigenvalue cutoff for
the Gram matrix was \(10^{-12}\). Increasing it to \(10^{-10}\) changes
the degree-14 total by \(0.000010\). For the contact integrals we used
Gauss quadrature in \(s\) on panels with endpoints
\(2,2.2,2.6,3.2,4,5,7,11,20,40,80\) and in \(1/s\) beyond 80. Reducing
the number of nodes per panel from 26 to 16 and the number in \(\mu\)
from 78 to 48 changes the totals by less than \(10^{-11}\).

\begin{table}[!htbp]
\centering
\caption{Contributions to the cubic coefficient at fixed mean strain.
The Gauss order is the number of nodes per panel of the graded volume
rule. The radius is in units of \(b\). The mobility column gives
\((s_3+\Theta_3)/C\).}
\begin{tabular}{@{}ccccccc@{}}
\toprule\noalign{}
\(P\) & \(\ell\) & Gauss order & Radius & Mobility & \(T\) & \(k_3\) \\
\midrule\noalign{}
8 & 2.0 & 6 & 48 & 0.00490 & 0.84990 & 2.23248 \\
10 & 2.0 & 6 & 48 & 0.00436 & 0.85415 & 2.23619 \\
12 & 1.3 & 6 & 48 & 0.00448 & 0.85216 & 2.23432 \\
12 & 2.0 & 5 & 60 & 0.00449 & 0.85477 & 2.23694 \\
12 & 2.0 & 6 & 48 & 0.00449 & 0.85477 & 2.23694 \\
14 & 2.0 & 6 & 48 & 0.00459 & 0.85500 & 2.23727 \\
\bottomrule
\end{tabular}
\end{table}

The spread of about 0.005 measures sensitivity to these choices. The
cubic estimate has no overall error bound. At \(\xi=0.2\), Eq.~(11) of
the main text gives 1.10214 for the pair factor through third order.
Using the unrounded degree-14 estimate with the quadratic polynomial of
Table~S8 gives 1.11405 for the three-body factor through the same order.
The two cubic polynomials thus reverse the ordering of the quadratic
polynomials. Establishing the ordering of the full factors at this
radius ratio requires control of the higher orders.

\section{S7. Numerical checks}\label{s7.-numerical-checks}

We checked the derivation and the numerical results by introducing
deliberate errors in selected tests (Table~S10). For Eq.~(S22) the
percentages refer to a unit energy norm. The range without the residual
term spans four perturbation directions. One test uses a mobility
\(c\,\mathbf I\) between all pairs of spheres, which does not depend on
their separation. It slows every relative motion by the factor \(1-c\),
so the coefficient must equal \(c_3(0)/(1-c)\). For the energy
inequality we obtained the maximum ratio in the 153-dimensional space
from the largest generalized eigenvalue of the two quadratic forms.

\begin{table}[!htbp]
\centering
\caption{Checks and their sensitivity to errors.}
\begin{tabular}{@{}
  >{\raggedright\arraybackslash}p{(\linewidth - 4\tabcolsep) * \real{0.5676}}
  >{\raggedright\arraybackslash}p{(\linewidth - 4\tabcolsep) * \real{0.1351}}
  >{\raggedright\arraybackslash}p{(\linewidth - 4\tabcolsep) * \real{0.2973}}@{}}
\toprule\noalign{}
\begin{minipage}[b]{\linewidth}\raggedright
Check
\end{minipage} & \begin{minipage}[b]{\linewidth}\raggedright
Difference
\end{minipage} & \begin{minipage}[b]{\linewidth}\raggedright
Effect of an error
\end{minipage} \\
\midrule\noalign{}
Flux error, Eq.~(S7), against the contact operator in Eq.~(S3) &
\(2\times10^{-15}\) & \(4\times10^{-3}\) \\
First of Eqs.~(S3) for the superposed response & \(10^{-20}\) &
\(8\times10^{-4}\) \\
\(\mathbf Q_0\) in Eq.~(S15) against direct integration & \(10^{-13}\) &
\(4\times10^{-3}\) \\
\(h_0\) inserted in Eq.~(S13) & \(9\times10^{-11}\) &
\(9\times10^{-2}\) \\
\(c_3^{\rm eq}\), Eq.~(S18), against direct solution of Eq.~(S13) &
\(2\times10^{-14}\) & \\
\(c_3^{\rm sup}\) by the two evaluations of Sec.~S1.6 &
\(2\times10^{-12}\) & above \(10^{-3}\) if one part of Eq.~(S19) is
omitted \\
Mobility \(c\,\mathbf I\) for all pairs: \(c_3(c)/c_3(0)=1/(1-c)\) at
\(c=0.3\) and 0.6 & \(3\times10^{-11}\) & \(-1.24\) or 99.6 in place of
1.4286 for sign errors at \(c=0.3\) \\
Energy density against an explicit \(9\times9\) mobility matrix &
\(10^{-11}\) & \\
Eq.~(S22) for trial fields perturbed by 2\%, 5\% and 10\% &
\(1.1\times10^{-5}\), \(6.7\times10^{-5}\), \(2.7\times10^{-4}\)
(quadratic) & \(1.2\times10^{-4}\) to \(7.0\times10^{-3}\) (linear)
without the residual term \\
Eq.~(S24) and its deviations for 400 random finite-dimensional problems
& all inside & 200 inside for a sign error \\
Eq.~(S25), integration by parts, for single functions (relative) &
\(1.5\times10^{-5}\) & order 1 \\
Identity behind Eq.~(S26) for single functions (relative) &
\(2\times10^{-11}\) & order 1 \\
Energy inequality behind Eq.~(S28): ratio of its two sides for 549
single fields and for all fields in a space of 153 dimensions & 0.24 to
0.94; at most 0.9964 & a ratio above 1 \\
Eq.~(S28) for the upper trial field of Ref.~{[}9{]} (relative) &
\(10^{-8}\) & 1\% or more \\
\bottomrule
\end{tabular}
\end{table}

\section{S8. Soft repulsion}\label{s8.-soft-repulsion}

\textbf{Model.} This calculation replaces the hard contact at \(r=2\) by
the inverse-power potential \(U/k_BT=(2/r)^n\). It uses the
Rotne--Prager--Yamakawa mobility {[}21{]}, {[}22{]}, the virial stress
and its own quadrature. The trial functions have the form of Eq.~(S20)
with \(\sigma_{ij}=2/r_{ij}\) and terms of total degree 3 to 8, 9 or 10.
The calculation shares the pair solver and the decomposition into
superposition and correction with the main calculation. For each set of
trial functions, quadratic interpolation through \(\xi=0\), 0.05 and 0.1
gives the coefficients in Table~S11.

\begin{table}[!htbp]
\centering
\caption{Coefficients at \(n=96\) for three sets of trial
functions.}
\begin{tabular}{@{}cccc@{}}
\toprule\noalign{}
Functions & \(c_3(0)\) & \(k_1\) & \(k_2\) \\
\midrule\noalign{}
76 & 1.8579 & 0.4780 & 0.0953 \\
104 & 1.8709 & 0.4688 & 0.0907 \\
138 & 1.8756 & 0.4656 & 0.0892 \\
\bottomrule
\end{tabular}
\end{table}

The same interpolation gives a pair slope of 0.4955 at \(n=96\),
compared with \(1/2\) for hard contact. All three values of \(k_1\) lie
below it and decrease as the set of functions grows. The loss of
correction energy offsets 42.5\%, 43.2\% and 43.4\% of the superposition
slope, compared with 43.2\% for hard contact.

\textbf{Limits of the test.} Two quantitative comparisons with hard
contact were specified before the calculations, and neither is
conclusive. The first was an extrapolation in \(1/n\) from \(n=96\), 192
and 384. The contact layer has a thickness of about \(2/n\), and the
pair grid with spacing 0.01 does not resolve it at \(n=192\) and 384. At
\(n=192\) and \(\xi=0\), the virial of the superposed responses, one of
the two parts of the superposition value, is \(-6\times10^{-5}\) on this
grid and \(-0.00404\) from a separate quadrature. The trial space also
matters. At \(n=192\), increasing the number of functions from 76 to 138
changes the secant slope of \(c_3(\xi)/c_3(0)\) between \(\xi=0\) and
0.1 from 0.48620 to 0.47316.

The second comparison extrapolated \(k_1\) at \(n=96\) in \(c_3(0)\) to
the range 1.8746 to 1.8979 estimated before the calculation. The result,
0.4499 to 0.4664, extends below the acceptance range of 0.453 to 0.473
but does not reach the rejection limits of 0.441 and 0.485. The test
therefore supports the sign of the difference between the three-body and
pair slopes at finite softness. It does not determine the hard-contact
limit.

\section{Supplement references}\label{supplement-references}

\raggedright

{[}S1{]} A. K. Townsend, \emph{stokesian-dynamics}, software, commit
6b9117d, 2025,
\href{https://github.com/Pecnut/stokesian-dynamics/commit/6b9117d1601c5e50dfea0475fd4f10d53447174a}{https://github.com/Pecnut/stokesian-dynamics}.

{[}S2{]} G. K. Batchelor and J. T. Green, ``The determination of the
bulk stress in a suspension of spherical particles to order \(c^2\),''
\emph{J. Fluid Mech.}, vol. 56, no. 3, pp.~401--427, 1972,
\url{https://doi.org/10.1017/S0022112072002435}.

{[}S3{]} D. J. Jeffrey and Y. Onishi, ``Calculation of the resistance
and mobility functions for two unequal rigid spheres in
low-Reynolds-number flow,'' \emph{J. Fluid Mech.}, vol. 139,
pp.~261--290, 1984, \url{https://doi.org/10.1017/S0022112084000355}.